\documentclass[conference,compsoc]{IEEEtran}

\usepackage[dvipsnames]{xcolor}
\usepackage{booktabs}
\usepackage{cite}
\usepackage{xurl} 

\usepackage{amsmath}
\usepackage{amsthm}
\usepackage{amsfonts}
\usepackage{xspace}
\usepackage{tabularx}
\usepackage[normalem]{ulem} 
\usepackage{bbold}

\usepackage{graphicx}

\usepackage[linesnumbered,ruled]{algorithm2e}
\SetAlFnt{\scriptsize} 
\SetKwBlock{KwOn}{on}{}
\SetKwBlock{KwPeriodically}{periodically}{}
\SetKwBlock{KwState}{state}{}
\SetKwBlock{KwAtomic}{atomically}{}
\SetKwBlock{KwConcurrently}{concurrently}{}
\SetCommentSty{textup} 
\SetKwComment{KwIttayComment}{(}{)} 
\SetKw{KwAnd}{and}
\SetKw{KwOr}{or}
\SetKw{KwSetTimer}{setTimer}
\SetKwBlock{KwExpTimer}{on timer expiration}{}
\SetKwFor{ForAll}{forall}{}

\SetKwBlock{BeginBlock}{}{}{}

\SetKwBlock{GammaOrdRand}{${\ord^\rand}$}

\newtheorem{theorem}{Theorem}
\newtheorem{observation}{Observation}
\newtheorem{claim}{Claim}
\newtheorem{lemma}{Lemma}
\newtheorem{corollary}{Corollary}
\newtheorem{definition}{Definition}
\newtheorem{example}{Example}
\newtheorem{proposition}{Proposition}
\newtheorem{remark}{Remark}

\newenvironment{restate}[1]{\begin{trivlist} \item {\bf #1 (restated)}. 
  \em} {\end{trivlist}}

\newcommand{\ord}{\ensuremath{\gamma_\textit{ord}}\xspace}

\newcommand{\rand}{\ensuremath{\textit{v}\xspace}}

\newcommand{\ls}{\ensuremath{\textit{ls}\xspace}} 
\newcommand{\lk}{\ensuremath{\textit{lk}\xspace}}

\newcommand{\mech}{\text{mechanism}}
\newcommand{\cred}{\text{credential}}

\newcommand{\acost}{\ensuremath{w}}
\newcommand{\wleak}{\ensuremath{\acost_{\textit{leak}}}\xspace}
\newcommand{\wloss}{\ensuremath{\acost_{\textit{loss}}}\xspace}
\newcommand{\wtheft}{\ensuremath{\acost_{\textit{theft}}}\xspace}

\newcommand{\wlk}{\ensuremath{\tilde{\acost}_{\textit{leak}}}\xspace}
\newcommand{\wls}{\ensuremath{\tilde{\acost}_{\textit{loss}}}\xspace}

\newcommand{\leaksec}{\ensuremath{\textit{leak-sec}}\xspace}
\newcommand{\losssec}{\ensuremath{\textit{loss-sec}}\xspace}

\newcommand{\loss}{\ensuremath{\textit{loss}}\xspace} 
\newcommand{\leak}{\ensuremath{\textit{leak}}\xspace}

\newcommand{\cost}{\ensuremath{\operatorname{cost}}\xspace}

\usepackage[hidelinks]{hyperref}

\begin{document}
\title{Optimal Authentication Against Budgeted Attacks}
\author{%
  \IEEEauthorblockN{Marwa Mouallem}
  \IEEEauthorblockA{Technion\\marwamouallem@campus.technion.ac.il}
  \and
  \IEEEauthorblockN{Ittai Abraham}
  \IEEEauthorblockA{a16z Frontier Research\\ittaia@gmail.com}
  \and
  \IEEEauthorblockN{Ittay Eyal}
  \IEEEauthorblockA{Technion\\ittay@technion.ac.il}
}
\maketitle

\begin{abstract}
Authentication is the basis for securing access to systems and resources.
It prevents attackers from gaining access as legitimate users (\emph{impersonation}) without denying those users access (\emph{lockout}).
Systems use \emph{credentials} such as passwords and hardware keys to authenticate users.
Because any single credential can be lost or leaked, an \emph{authentication mechanism} specifies which combinations of credentials grant access.
Prior work models credential loss and leakage as independent events with fixed probabilities and chooses mechanisms that minimize the probability of impersonation or lockout.
But attackers are strategic: Within a budget, they choose which credential faults to cause, for example by phishing or stealing hardware keys. 

We introduce a framework for optimizing resistance to impersonation and lockout given attack costs.
A mechanism's \emph{security level} is the minimum cost of an attack that causes impersonation or lockout.
For~${n}$ credentials with given loss and leak costs, we derive an exact expression for the highest security level any mechanism achieves.
We discover a surprising computational separation: computing this cost is NP-hard, yet we construct an optimal mechanism in~${O(n)}$ time.
We provide a pseudo-polynomial exact algorithm and a polynomial-time approximation scheme for this mechanism's security level.

In practice, attack costs are not known exactly, so we also analyze mechanisms constructed based on cost estimates.
When each estimate is accurate within a factor of~${\rho}$, any mechanism optimal for the estimates achieves at least~${1/\rho^2}$ of the optimal security under the true costs; the bound is tight.
Thus, with only estimates and no knowledge of the attacker's budget, designers can construct approximately optimal mechanisms.
\end{abstract}
 


\section{Introduction}
\label{sec:introduction}

Authentication stands at the basis of security. 
It guards, for example, online banking~\cite{psd2_directive}, email~\cite{google_2sv_2022}, organizational systems~\cite{eo14028}, and cryptocurrency assets~\cite{walleddesign}.
To prove their identity, users present \emph{credentials} like passwords, biometrics~\cite{Biometric}, and hardware keys~\cite{FIDO2}.
%
%
%
But any one credential can be \emph{lost}, which deprives the user of it, \emph{leaked}, which makes it available to the attacker as well, or \emph{stolen}, which does both.
To withstand a fault of any one credential, users and services combine several in an \emph{authentication mechanism}, which specifies what combinations grant access~\cite{MFA,amft2023mfa_recovery}.
Deployed systems already use many credentials~\cite{google_2sv_2022,apple_recovery_contact,apple_recovery_key, slip39}.
For example, AWS supports eight MFA devices per root user~\cite{aws_root_mfa_recovery}, and context signals such as location and login time serve as additional, hidden credentials~\cite{wiefling2019rba,wiefling2023complexity}.

Authentication can fail in two ways.
\emph{Impersonation} occurs when an attacker gains access as the user,
and \emph{lockout} occurs when the user loses access to her own account.
An authentication mechanism should therefore prevent both impersonation and lockout, facing a trade-off:
Requiring more credentials makes impersonation harder because the attacker must obtain more of them, but makes lockout easier because fewer losses suffice to block the user's access.

Previous work~(\S\ref{sec:related}) proposed and deployed various authentication mechanisms~\cite{SoK_The_Quest_to_Replace_Passwords,MFA}.
A more recent line of work~\cite{walleddesign, interactive_auth, mouallem2023asynchronous} evaluates authentication mechanism security, assuming the credential states are given or are probabilistically distributed. 
However, credential faults can be induced strategically: an attacker may choose which credentials to compromise subject to a budget.
Credential compromise is sold as a service: in a controlled study, a hack-for-hire service delivered a phished Gmail password for a reported \$100~\cite{mirian2019hackforhire}.
A SIM swap redirects a victim's calls and authentication messages to the attacker; in one documented scheme attackers pay per swap~\cite{doj_carter_simswap_2026}.
{In general systems security, attack-tree methods~\cite{schneier1999attacktrees,mauw2005foundations} consider attack costs, but do not address choosing the mechanism against a strategic attacker.}

In the problem at hand~(\S\ref{sec:model}), a user seeks access and an attacker seeks to impersonate the user or cause lockout.
Initially, every credential is available only to the user.
The attacker can cause the \emph{loss}, \emph{leak}, or \emph{theft} of a credential. 
Each attack has a \emph{cost} determined by the credential and the attack type, and the cost of attacking several credentials is the sum of the individual attack costs.
Messages eventually arrive, with no bound on their delay, so interaction cannot improve security~\cite{mouallem2023asynchronous}.
Therefore, a mechanism is a rule over which combinations of credentials grant access. 
The user and the attacker can prove access to any credentials they hold and none they lack.
We define a mechanism's \emph{security level} as the minimum total cost of an attack that causes impersonation or lockout.
The mechanism is secure against every attacker whose budget is below this level.

Given a fixed set of~${n}$ credentials and its attack costs, our goal is to choose an authentication mechanism that maximizes this security level.
Treating either impersonation or lockout as a successful attack means the weaker of the two defenses determines the security level, so maximizing it can trade resistance to one failure type for the other.
With dozens of credentials, brute force is not feasible.
Evaluating even a single mechanism means finding the cheapest among exponentially many attacks, and the number of candidate mechanisms, the monotone Boolean functions of~${n}$ variables, grows super-exponentially~\cite{walleddesign}: it exceeds~${10^{12}}$ for seven credentials and~${10^{22}}$ for eight.

We derive~(\S\ref{sec:async}) an exact expression for the highest security level achievable by any authentication mechanism given the attack costs.
Our central result is a computational separation between design and evaluation: an optimal mechanism is easy to construct, but its security level is hard to compute.
Computing the security level of a given mechanism and computing the highest achievable security level given a set of credentials are both NP-hard problems. 
These results follow from reducing {Weighted Set Cover} to computing the security level of a mechanism and {Partition} to computing the highest achievable security level.
Yet we construct a mechanism with the maximum security level in only~${O(n)}$ time.
The mechanism accepts a credential set when acquiring that set (causing leak or theft) costs the attacker at least as much as making all remaining credentials unavailable to the user (causing loss or theft).

The construction yields an optimal mechanism without computing its security level.
But designers often need to know the security level: the mechanism is secure against every attacker whose budget is below it, and the level lets us compare the security achievable with different credential sets.
We therefore approximate the optimal security levels~(\S\ref{sec:hardness}).
Since computing these levels is NP-hard, we develop a pseudo-polynomial exact algorithm and a fully polynomial-time approximation scheme.
For integer costs, an exact dynamic program processes credentials one at a time.
For each attainable leak cost, it stores the maximum total loss cost among credential subsets with that leak cost.
This avoids enumerating all subsets and computes the optimal security level in pseudo-polynomial time, polynomial in~$n$ and the sum of the costs.
For rational costs, we use rounding to obtain a fully polynomial-time approximation scheme.
For any~$\varepsilon>0$, our scheme approximates the optimal security level within a factor of~$1+\varepsilon$ in time polynomial in the input length and in~$1/\varepsilon$.
The approximation gives lower and upper bounds on the optimal security level.

In practice, the true attack costs are not known precisely, so designers of authentication mechanisms must rely on estimated costs.
We therefore quantify~(\S\ref{sec:cost_uncertainty}) how errors in these estimates affect the security of a mechanism designed using them.
If every attack cost is estimated within a factor of~${\rho>1}$ of its true value, any mechanism optimal for the estimates achieves at least~${\rho^{-2}}$ of the optimal security level at the true costs, and this bound is tight.
These guarantees give designers explicit conditions under which approximate cost information suffices to justify a mechanism choice.

In summary, our contributions are: 
(1) a model for authentication with a budgeted attacker, 
(2) a formula for the optimal security level given a credential set and a proof that computing it is NP-hard,
(3) an optimal mechanism constructed in~${O(n)}$ time,
(4) a pseudo-polynomial exact algorithm for integer costs for calculating the optimal security level,
(5) a fully polynomial-time approximation scheme for rational costs for calculating the optimal security level, and
(6) a tight security guarantee for mechanisms designed using estimated costs.


In practice~(\S\ref{sec:conclusion}), services that combine several credentials can use our algorithm with their case-specific cost estimates to evaluate and to maximize their security.

\section{Related Work}
\label{sec:related}
Authentication research considers both the credentials used to prove identity and the mechanisms that combine them.
Bonneau et al.~\cite{SoK_The_Quest_to_Replace_Passwords} compare authentication schemes, ways of proving identity such as passwords, hardware keys, and biometrics, across security, usability, and deployability, showing the trade-offs involved in replacing passwords.
They rate one scheme at a time but do not choose which combinations of credentials grant access.
Zimmermann et al.~\cite{keep_on_rating} extend this comparison to additional authentication schemes.
Their ratings support choosing a scheme by the features it offers.
Recovery methods make this choice more involved: An account with login and recovery routes is guarded not by one scheme but by a mechanism that combines several credentials.
Amft et al.~\cite{amft2023mfa_recovery} evaluate the security and usability of deployed multi-factor authentication recovery methods, identifying weaknesses that can undermine the primary authentication method.
Hammann et al.~\cite{access_graphs} model the links among a user's accounts, devices, and credentials as a graph and identify, for a given setup, how an attacker can gain access and how the user can be locked out.
None of these works considers attack costs.

Deployed login and recovery mechanisms combine many credentials.
AWS allows eight MFA devices per root user~\cite{aws_root_mfa_recovery}, Apple adds up to five recovery contacts and a recovery key to a user's trusted devices and phone numbers~\cite{apple_recovery_contact,apple_recovery_key}, and SLIP-39 splits a wallet seed into multiple shares~\cite{slip39}.
Beyond the credentials a user holds, many systems treat context as hidden credentials.
Microsoft Entra ID Protection evaluates thirty named risk detections~\cite{entra_risk_detections}, and black-box studies show Google, Amazon, Facebook, and LinkedIn react to multiple hidden credentials such as IP geolocation, language, and login time~\cite{wiefling2019rba,wiefling2023complexity}. 
Each such signal is a credential: The attacker can forge it at some cost, and the user can lose it.
Because evaluating even one mechanism means finding its cheapest successful attack among exponentially many, brute-force search for an optimal mechanism is not feasible with many credentials.

Eyal~\cite{walleddesign} formalizes cryptocurrency wallet access rules as monotone Boolean functions of credential availability, each specifying which credential combinations grant access.
Given probabilities of credential loss, leak, and theft, he evaluates the probability that the user retains access while the attacker cannot, and searches for optimal rules.
Our attacker chooses which faults to cause within a budget, so a mechanism must withstand every attack she can afford.

Maram et al.~\cite{interactive_auth} study mechanisms that interact with the user and attacker over a synchronous network, in which communication delays are bounded.
They characterize a mechanism's security by the scenarios in which it succeeds, where a scenario specifies which credentials are available to the user and to the attacker.
Unlike their synchronous network, ours is asynchronous: Messages eventually arrive, with no bound on their delay.
Mouallem and Eyal~\cite{mouallem2023asynchronous} show that in an asynchronous network every authentication mechanism, interactive or not, is dominated by a monotone Boolean function of credential availability, a rule that specifies which credential combinations grant access.
The rule succeeds whenever the original mechanism does.
Like Eyal, they search for such rules with approximately optimal success probability under given credential-fault probabilities.
We rely on their result and consider mechanisms that are Boolean functions of credential availability.
Because faults are not random but chosen by the attacker, we seek the mechanism that is most expensive to defeat rather than the one most likely to succeed.

Attack trees price an attack by decomposing it into elementary steps, each with its own cost.
Schneier~\cite{schneier1999attacktrees} describes how to combine the costs of these steps to find a cheapest successful attack, and Mauw and Oostdijk~\cite{mauw2005foundations} give attack trees and their analysis a formal definition.
Buldas et al.~\cite{buldas2006rational} model a rational attacker who weighs an attack's cost and success probability against its gain: She attacks only when doing so is profitable, but is not limited by a budget.
More recently, Lopuha\"a-Zwakenberg and Stoelinga~\cite{lopuhaa2023costdamage} give the attacker a budget, as we do, and compute the most damage she can cause on a given attack tree.
All of these attack-tree analyses take the system as an input and evaluate attacks on it.
Applied to authentication, they evaluate a mechanism that has already been chosen.
In our problem, the mechanism is the output: Among all mechanisms on a given set of credentials, we choose one that maximizes the cost of its cheapest successful attack.
We construct it without computing this cost, which we show is NP-hard even for a single given mechanism.


\section{Model}
\label{sec:model}

We formalize the \emph{authentication under budgeted attacks} problem (\S\ref{sec:model:auth_under_budgeted_attacks}), specifying its participants and their behavior. 
Then we define the attacker's capabilities, costs, and the security guarantee of a mechanism against budgeted attacks~(\S\ref{subsec:adversarial_model}).


\subsection{Credentials and Authentication Mechanisms}
\label{sec:model:auth_under_budgeted_attacks}
The system comprises an \emph{authentication mechanism}~${M}$ and two players, a \emph{user}~${U}$ and an \emph{attacker}~${A}$.
Each player seeks to authenticate to the system by convincing the mechanism that she is the user.
To do so, she must prove access to a sufficient set of \emph{credentials}.
Credentials may include data (e.g., passwords), biometric properties (e.g., fingerprints), or physical objects (e.g., phones or smart cards).
We abstract away the details of how credentials are used to authenticate and assume that the mechanism can verify whether a player has access to a credential or not.
A credential is \emph{available} to a player if the player can prove to the mechanism that she has access to it.
We assume that credentials are ideal:
A player can prove she has access to any subset of her credentials in one message, and cannot prove availability of any credential she lacks, including by guessing, forgery, or replay of another player's proof.

Let~${n\geq 1}$ and denote by~${C = \{c_1, c_2, \ldots, c_n\}}$ the set of credentials.
Each credential ${ c_i }$ can be in one of four \emph{states}~\cite{walleddesign}:
(1) \emph{Safe}: Available only to the user.
(2) \emph{Loss}: Unavailable to both the user and the attacker.
(3) \emph{Leak}: Available to both the user and the attacker.
(4) \emph{Theft}: Available only to the attacker.


A \emph{scenario} is a vector~${\sigma \in \{ \text{safe, loss, leak, theft} \}^n}$ describing the states of all credentials.
For a given scenario~${ \sigma}$, we denote binary \emph{availability vectors} for the user~${\sigma^U}$ and for the attacker~${\sigma^A}$ as follows:
\[
\sigma^U_i = \begin{cases}
1 & c_i \text{ is available to the user in } \sigma \\
0 & \text{otherwise}
\end{cases}
\]
\[
\sigma^A_i = \begin{cases}
1 & c_i \text{ is available to the attacker in } \sigma \\
0 & \text{otherwise}.
\end{cases}
\]

An \emph{authentication mechanism} is a non-constant monotone Boolean function of credential availability
\[
M:\{0,1\}^n\to\{0,1\}.
\]
We say that a player with availability vector~${q\in\{0,1\}^n}$ \emph{can authenticate} under~${M}$ if~${M(q)=1}$.
Monotonicity means that for all~${q,q'\in\{0,1\}^n}$, if~${q_i\le q'_i}$ for every~${i\in\{1,\dots,n\}}$, then~${M(q)\le M(q')}$, i.e., having access to additional credentials cannot prevent authentication.
Non-constant means that there exist~${q,q'\in\{0,1\}^n}$ with~${M(q)=0}$ and~${M(q')=1}$. 
We justify this choice of representation in Appendix~\ref{app:async_budget_reduction}.
For every credential set~${S\subseteq C}$, denote by~${\mathbf{1}_S\in\{0,1\}^n}$ its availability vector, that is,~${(\mathbf{1}_S)_i=1}$ if and only if~${c_i\in S}$.
With a slight abuse of notation, we use~${M(S)}$ as shorthand for~${M(\mathbf{1}_S)}$.
A mechanism~${M}$ \emph{accepts} a credential set~${S\subseteq C}$ if~${M(S)=1}$, i.e., if the credentials in~${S}$ suffice to authenticate.
Otherwise,~${M}$ \emph{rejects}~${S}$.
We call~${S}$ a \emph{minimal accepted set} of~${M}$ if~${M}$ accepts~${S}$ but rejects every proper subset of~${S}$.

A mechanism \emph{succeeds} in a scenario if the user can authenticate with her available credentials and the attacker cannot.

\begin{definition}[Success]
\label{def:success}
A mechanism~${M}$ is \emph{successful} in a scenario~${\sigma}$ if
\[
M(\sigma^U)=1 \quad\text{and}\quad M(\sigma^A)=0.
\]
Otherwise, ${M}$ \emph{fails} in~${\sigma}$.
\end{definition}

A failure implies either \emph{impersonation} if the attacker authenticates,~${M(\sigma^A)=1}$, or \emph{user lockout} if the user cannot,~${M(\sigma^U)=0}$; both might occur in the same scenario.

\subsection{Adversarial Model and Attack Costs}
\label{subsec:adversarial_model}

The attacker has a budget~$b \in \mathbb{R}_{\ge 0}$.
She can perform a \emph{loss}, \emph{leak}, or \emph{theft} attack on a credential to change its state to loss, leak, or theft, respectively.
Each attack incurs a credential-specific cost that represents the resources required to perform the attack.
\begin{definition}[Credential Attack Cost]
For all credentials~$c\in C$ and for all attack types~$a \in \{\text{loss}, \text{leak}, \text{theft}\}$, the attacker has a cost~$\acost_a(c) \in \mathbb{R}_{>0}$.
\end{definition}

To affect multiple credentials, the attacker must perform multiple attacks, whose costs are additive.

\begin{definition}[Attack cost]
\label{def:attack_cost}
Let~$C = \{c_1, c_2, \ldots, c_n\}$ be the set of credentials,~$\sigma$ a scenario, and~$\acost_a(c_i)$ the cost of performing attack~${a\in  \{\text{loss}, \text{leak}, \text{theft}\}}$ on credential~$c_i$.
The \emph{cost} of an attack that produces scenario~$\sigma$ is
\[
\cost(\sigma) :=
\sum_{i:\,\sigma_i \neq \text{safe}} \acost_{\sigma_i}(c_i),
\]
with the empty sum equal to~$0$.
The function~$\cost(\cdot)$ is the \emph{attack cost function}.
\end{definition}

The attacker may perform any attack that produces a scenario~$\sigma$ with~$\cost(\sigma) \le b$.
Any credential that the attacker does not attack remains safe.
An attack \emph{defeats} a mechanism~${M}$ if it produces a scenario in which~${M}$ fails.

\begin{definition}[$b$-Secure mechanism]
\label{def:secure}
Let~$\cost(\cdot)$ be an attack cost function.
A mechanism~${M}$ is \emph{secure against attacks with budget~${b}$} if~${M}$ is successful in every scenario~${\sigma}$ with~${\cost(\sigma) \le b}$.
\end{definition}

To simplify notation, we categorize attack costs into \emph{extended-loss attack cost} and \emph{extended-leak attack cost} based on their impact on credential~${c_i}$'s availability:
An extended-loss cost on~${c_i}$ is the cost of making~${c_i}$ unavailable to the user.
It is the minimum cost of performing either a loss or a theft attack on~${c_i}$,~${\wls(c_i):=\min(\wloss(c_i),\wtheft(c_i))}$.
Similarly, an extended-leak cost on~${c_i}$ is the cost of making~${c_i}$ available to the attacker.
It is the minimum cost of performing either a leak or a theft attack on~${c_i}$,~${\wlk(c_i):=\min(\wleak(c_i),\wtheft(c_i))}$.
We collect all extended costs in the \emph{cost vector}~${\mathbf{w}=(\wls,\wlk)\in\mathbb{R}_{>0}^{2n}}$.
We parameterize security by~${\mathbf{w}}$.


\begin{definition}[Security level]
\label{def:security_level}
Let~$\cost(\cdot)$ be an attack cost function and~${\mathbf{w}}$ its cost vector.
The \emph{security level} of~${M}$ at costs~${\mathbf{w}}$ is the minimum cost of a scenario in which it fails:
\[
t(M;\mathbf{w}) := \min_{\sigma:\,M\text{ fails in }\sigma}\cost(\sigma).
\]
\end{definition}
The security level is strictly positive because~${M}$ succeeds in the all-safe scenario and all attack costs are positive.
Consequently, for every~${b\ge0}$, ${M}$ is secure against attacks with budget~${b}$ if and only if~${b<t(M;\mathbf{w})}$.
The \emph{optimal security level} of~${C}$ at costs~${\mathbf{w}}$ is the highest security level of any mechanism on~${C}$,~${t^*(C;\mathbf{w}):=\max_{M'}t(M';\mathbf{w})}$, where~${M'}$ ranges over all mechanisms on~${C}$.
We call a mechanism~${M}$ \emph{optimal at}~${\mathbf{w}}$ if ${t(M;\mathbf{w})=t^*(C;\mathbf{w})}$.
When the costs are fixed, we omit~${\mathbf{w}}$ and write~${t(M)}$ and~${t^*(C)}$.



\section{Optimal Authentication Mechanisms}
\label{sec:async}

Given a fixed set of credentials~${C}$ and their attack cost vector~${\mathbf{w}}$, we seek the authentication mechanism with the highest security level.
As the costs are fixed throughout this section, we omit~${\mathbf{w}}$ and write~${t(M)}$ and~${t^*(C)}$.
First, we identify the cheapest attacks against a fixed mechanism~(\S\ref{subsec:security_level}), 
then derive the best security level achievable by any mechanism~(\S\ref{subsec:exact_formula}).
We show that evaluating the security level is NP-hard~(\S\ref{subsec:value_hardness}).
We separate choosing an optimal mechanism from computing its security. 
We construct an optimal mechanism efficiently directly from the attack costs even though computing its security level is NP-hard~(\S\ref{subsec:balanced_construction}).

We illustrate our results on a running example.
\begin{example}[Running example]
\label{ex:running}
Let~${C=\{c_1,c_2,c_3,c_4\}}$ be a set of four credentials.
Each credential~${c_i}$ has equal extended loss and leak costs~${\wls(c_i)=\wlk(c_i)}$, which are~${9}$ for the strong credentials~${c_1}$ and~${c_2}$ and~${2}$ for the weak credentials~${c_3}$ and~${c_4}$.
\end{example}
The symmetry of the running example keeps the arithmetic simple while illustrating the key concepts.
The general characterization and optimal construction allow arbitrary positive costs, including unequal loss and leak costs.

\subsection{Security Against Budgeted Attacks}
\label{subsec:security_level}
To optimize security, we first characterize the cheapest attacks that cause a given mechanism to fail.
Let~$M$ be a mechanism with~$n$ credentials~${C=\{c_1,\ldots,c_n\}}$.
For any credential subset~${S\subseteq C}$, denote its total extended leak and loss costs by~${\wlk(S)=\sum_{c\in S}\wlk(c)}$ and~${\wls(S)=\sum_{c\in S}\wls(c)}$.
Since~$M$ is monotone, it has a disjunctive normal form (DNF) with no negations~\cite{Analysis_of_bool_functions}:
there exist nonempty sets~$e_1,\ldots,e_m\subseteq C$ such that for every availability vector~${q\in\{0,1\}^n}$,
\[
M(q)=\bigvee_{i=1}^{m}\;\Bigl(\bigwedge_{j:\,c_j\in e_i}q_j\Bigr).
\]
We choose this representation to be minimal: no~$e_i$ contains another~$e_j$ for~$i\neq j$.
Then, the mechanism~$M$ accepts a set~$S$ if and only if it contains some~$e_i$, so the~$e_i$ are exactly the minimal accepted sets of~$M$.
We refer to each~$e_i$ as a \emph{term}, identifying it with the corresponding conjunction.
Notice that an attacker can authenticate by leaking one whole term~$e_i$, or lock out the user by causing the loss of a set~$H\subseteq C$ that intersects every term~$e_i$.
The latter is a \emph{hitting set}. 
The following criterion characterizes security at a given budget.

\newcommand{\securityCriterionStatement}{%
    Let~$M$ be a mechanism with terms~$e_1,\ldots,e_m$ in its minimal DNF and let~$\wlk$ and~$\wls$ be the extended leak and loss costs of its credentials.
    ${M}$ is secure against an attack with budget~${b}$ if and only if
    \begin{enumerate}
        \item
        for every set~${e_i}$,~${\wlk(e_i) > b}$, and
        \item
        for every subset of \cred s~${H}$ with cost~${\wls(H) \leq b}$, there exists a set~${e_j}$
        such that~${H\cap e_j = \emptyset}$.

    \end{enumerate}
}
\begin{observation}
    \label{thm:secureMechCriteria}
    \securityCriterionStatement
\end{observation}
The proof shows that each violation yields an affordable attack, and that any successful attack either gives the attacker a whole term or removes a hitting set from the user.
The full proof is in Appendix~\ref{app:security_characterization_proofs}.

Observation~\ref{thm:secureMechCriteria} reduces security against a budget to two costs: the cheapest extended-leak attack on a whole term and the cheapest extended-loss attack on a hitting set.
We name these costs so that we can express a mechanism's security level in terms of its two failure modes.

\begin{definition}[Leak-security and loss-security]
\label{def:leak_loss_security}
Let~${M}$ be a \mech~of~${n}$ \cred s with~$m$ terms in its minimal DNF representation, let~${\{e_i\}_{i\in[m]}}$ be its minimal terms, and let~${\mathbf{w}=(\wls,\wlk)}$ be the cost vector.
The \emph{leak-security} and \emph{loss-security} of~${M}$ at costs~${\mathbf{w}}$ are the costs of the cheapest extended-leak attack that satisfies~${M}$ and of the cheapest extended-loss attack that blocks it, respectively:
\begin{align*}
    \leaksec(M;\mathbf{w}) &:= \min_{i\in[m]}\wlk(e_i), \\
    \losssec(M;\mathbf{w}) &:= \min\big\{\wls(H) : H\subseteq C,\\
    &\qquad\qquad H\cap e_i\neq\emptyset\ \ \forall i\in[m]\big\}.
\end{align*}
\end{definition}

As with~${t(M)}$, we omit~${\mathbf{w}}$ and write~${\leaksec(M)}$ and~${\losssec(M)}$ while the costs are fixed.
Both minima are attained and positive because the credential set is finite, all costs are positive, and the mechanism is non-constant. 
With Observation~\ref{thm:secureMechCriteria}, this characterizes the security level:

\newcommand{\securityLevelStatement}{%
For every mechanism~${M}$, its security level is
\[
    t(M) = \min\big(\leaksec(M),\ \losssec(M)\big).
\]
}
\begin{corollary}[Security level]
    \label{cor:secureMechAttackBudget}
    \securityLevelStatement
\end{corollary}
The proof rewrites the two conditions of Observation~\ref{thm:secureMechCriteria} as~${b<\leaksec(M)}$ and~${b<\losssec(M)}$.
Security holds below their minimum, while a cheapest attack is affordable at equality; the full proof is in Appendix~\ref{app:security_characterization_proofs}.

In Example~\ref{ex:running}, accepting any two credentials gives leak-security~${4}$ (acquire~${\{c_3,c_4\}}$) and loss-security~${13}$ (remove~${\{c_1,c_3,c_4\}}$).
Requiring three credentials swaps these values, so both rules have security level~${4}$.

\subsection{Optimal Security Level}
\label{subsec:exact_formula}
Having characterized the security of a fixed mechanism, we now ask how high that security can be over all mechanisms on the same set of credentials.
The idea is to consider, for each credential set, the consequences of accepting or rejecting it.
Given a mechanism~$M$, for any subset of credentials~${S\subseteq C}$, either~${M(S)=1}$ and an extended-leak attack on~${S}$ defeats~${M}$, or~${M(S)=0}$ and an extended-loss attack on~${C\setminus S}$ defeats~${M}$. 
Thus,~$M$'s security level is bounded by~${\max\big(\wlk(S),\wls(C\setminus S)\big)}$ for every~${S}$.
The minimum over~${S}$ therefore bounds the security of every mechanism.

\begin{theorem}[Optimal security level]
\label{thm:exact_t_star}
Let~${C}$ be a set of~${n}$ credentials with extended-loss costs~${\wls(\cdot)}$ and extended-leak costs~${\wlk(\cdot)}$.
The maximum security level achievable by any authentication mechanism on~${C}$ is
\begin{equation}
\label{eq:t_star_definition}
\begin{aligned}
t^*(C) &= \min_{S\subseteq C} \max\big(\, \wlk(S),\ \ \wls(C) - \wls(S) \,\big)\\
&= \min_{S\subseteq C} \max\big(\, \wlk(S),\ \ \wls(C\setminus S) \,\big).
\end{aligned}
\end{equation}
The value~${t^*(C)}$ is strictly positive.
Moreover, the Boolean function~${M^*}$ with~${M^*(S') = 1}$ if and only if~${\wlk(S') \ge t^*(C)}$ is an authentication mechanism that has a security level of~${t^*(C)}$. 
\end{theorem}

\begin{proof}
We prove the three claims in order.

\textbf{\boldmath${t^*(C)}$ is strictly positive:}
Every partition~${(S,C\setminus S)}$ has a nonempty side because~${n\ge1}$, and the corresponding leak or loss cost is strictly positive.
The minimum of the finitely many positive maxima over all subsets of~${C}$ in the definition of~${t^*(C)}$ is therefore strictly positive.

\textbf{No mechanism exceeds~\boldmath${t^*(C)}$:} 
Let~${M}$ be a monotone mechanism with security level~${t(M)}$,
and let~${S_0\subseteq C}$ be a subset achieving the minimum in the definition of~${t^*(C)}$, so that~${t^*(C)=\max\big(\wlk(S_0),\wls(C)-\wls(S_0)\big)}$;
in particular, ${\wlk(S_0)\le t^*(C)}$ and ${\wls(C)-\wls(S_0)\le t^*(C)}$.
The mechanism~${M}$ either accepts or rejects~${S_0}$.
We treat the two cases separately.

\emph{If~${M(S_0)=1}$}:
Since~${M}$ accepts~${S_0}$, this set contains a minimal accepted set~${e_i}$.
The extended-leak costs are nonnegative, so~${\wlk(e_i)\le\wlk(S_0)}$.
Together with Definition~\ref{def:leak_loss_security} and Corollary~\ref{cor:secureMechAttackBudget} we have
\[
t(M)\le\leaksec(M)\le \wlk(e_i) \le \wlk(S_0)\le t^*(C).
\]

\emph{If~${M(S_0)=0}$}:
Every minimal accepted set~${e_i}$ must intersect~${C\setminus S_0}$: otherwise, ${e_i\subseteq S_0}$, and monotonicity implies~${M(S_0)=1}$, a contradiction.
Therefore~${C\setminus S_0}$ is a hitting set, and Definition~\ref{def:leak_loss_security} and Corollary~\ref{cor:secureMechAttackBudget}, together with the additivity of~${\wls}$, give
\begin{align*}
t(M)&\le\losssec(M)\le\wls(C\setminus S_0)\\
&=\wls(C)-\wls(S_0)\le t^*(C).
\end{align*}
In both cases, we obtain the upper bound
\begin{equation}
\label{eq:t_star_upper_bound}
t(M)\le t^*(C).
\end{equation}

\textbf{\boldmath${M^*}$ is a mechanism with security level~\boldmath${t^*(C)}$:}
To verify that~${M^*}$ is a mechanism, we show that it is monotone and non-constant.
We first show that~${M^*}$ is monotone.
Let~${S'\subseteq S''\subseteq C}$ with~${M^*(S')=1}$. 
By the definition of~$M^*$, this means~${\wlk(S')\ge t^*(C)}$.
Since the extended-leak costs are nonnegative, adding credentials cannot decrease the leak cost, so~${\wlk(S'')\ge\wlk(S')\ge t^*(C)}$ and, again by definition of~$M^*$,~${M^*(S'')=1}$.
To show that~${M^*}$ is not constant, notice that~${M^*}$ rejects the empty set because~${\wlk(\emptyset)=0<t^*(C)}$, and accepts~${C}$, since taking~${S=C}$ in Equation~\ref{eq:t_star_definition} gives~${t^*(C)\le\wlk(C)}$.

We now show that~${t(M^*)\ge t^*(C)}$.
By definition of~${M^*}$, every set that~${M^*}$ accepts costs at least~${t^*(C)}$ to leak, so~${\leaksec(M^*)\ge t^*(C)}$.
Again by definition of~${M^*}$, every set that~${M^*}$ rejects costs less than~${t^*(C)}$ to leak.
Let~${\bar{S}}$ be a set that~${M^*}$ rejects, so~${\wlk(\bar{S})<t^*(C)}$.
Since the minimization defining~${t^*(C)}$ is over all subsets of~${C}$, its value is at most the objective evaluated at any particular subset, including~${\bar{S}}$.
This holds whether or not~${\bar{S}}$ attains the minimum, so
\begin{align*}
t^*(C)
&= \min_{S\subseteq C}\max\big(\wlk(S),\wls(C\setminus S)\big)\\
&\le \max\big(\wlk(\bar{S}),\wls(C\setminus \bar{S})\big).
\end{align*}
The first argument of this maximum is strictly below~${t^*(C)}$, so the second must be at least~${t^*(C)}$. 
Thus, for every set~${\bar{S}}$ that~${M^*}$ rejects,
\begin{equation}
\label{eq:t_star_rejected_complement}
\wls(C\setminus \bar{S})\ge t^*(C).
\end{equation}
A set~${H}$ hits every term of~${M^*}$ if and only if each term contains at least one credential in~${H}$.
Equivalently, no term is contained in~${C\setminus H}$, which means that~${M^*}$ rejects~${C\setminus H}$.
Applying Equation~\ref{eq:t_star_rejected_complement} with~${\bar{S}=C\setminus H}$ therefore gives~${\wls(H)\ge t^*(C)}$ for every hitting set~${H}$.
Since~${\losssec(M^*)}$ is the minimum loss cost of such a hitting set, we obtain~${\losssec(M^*)\ge t^*(C)}$.
Both loss and leak security are at least~${t^*(C)}$, so~${t(M^*)\ge t^*(C)}$.
Combining this with the upper bound in Equation~\ref{eq:t_star_upper_bound} proves~${t(M^*)=t^*(C)}$.
\end{proof}

Consequently, a mechanism secure against attacks with budget~${b}$ exists if and only if~${b<t^*(C)}$.

\begin{remark}[Zero attack costs]
Our model assumes strictly positive attack costs.
For optimal mechanism design, credentials with zero extended-loss or extended-leak cost can be ignored without reducing the highest achievable security level.
If every credential has at least one zero extended cost, every mechanism has security level zero.
We discuss this extension in Appendix~\ref{app:zero_cost_credentials}.
\end{remark}

In Example~\ref{ex:running}, the two arguments of the maximum sum to~${22}$ for every subset~${S}$, so the larger is at least~${11}$.
Taking~${S=\{c_1,c_3\}}$ makes both arguments equal to~${11}$, establishing~${t^*(C)=11}$.

\subsection{NP-hardness of Optimal Security}
\label{subsec:value_hardness}
Theorem~\ref{thm:exact_t_star} gives an optimal mechanism~${M^*}$, but specifying it requires the value~${t^*(C)}$.
We therefore examine the cost of computing this value.
We do so by reducing from the NP-complete Partition problem~\cite{garey_johnson}.

\begin{remark}[Computational model]
For computational claims, we assume that costs and budgets are rational numbers, to allow finite exact representations. 
Their numerators and denominators are encoded in binary, so representation length grows logarithmically with numerical magnitude. 
Running-time bounds count arithmetic operations, comparisons, and rounding operations as single steps.
We separately analyze bit complexity for binary-encoded rational inputs; hardness results refer to the standard bit model.
\end{remark}

\begin{theorem}
\label{thm:partition_hard}
Let~$C$ be a set of~${n}$ credentials with positive extended-loss and extended-leak costs.
Computing the optimal security level~${t^*(C)}$ is NP-hard.
\end{theorem}

We prove that deciding whether~${t^*(C)}$ equals a given value is NP-hard, even when each credential's two costs are equal positive integers.

\begin{proof}
We reduce from the NP-complete {Partition} problem~\cite{garey_johnson}.

\textbf{The reduction.}
An instance of the Partition problem consists of positive integers~${x_1,\dots,x_n}$.
Let~${X=\sum_{i=1}^n x_i}$ be their sum.
The question is whether there exists a subset of indices~${I\subseteq\{1,\dots,n\}}$ such that
\[
\sum_{i\in I}x_i = X/2.
\]
We will construct a credential set~${C}$ whose optimal security level equals~${X/2}$ exactly when such a subset exists.

For each integer~${x_i}$, we create one credential~${c_i}$ and assign both its extended loss and leak costs the value~${x_i}$:
\[
\wls(c_i)=\wlk(c_i)=x_i.
\]
Let~${C=\{c_1,\dots,c_n\}}$.
This construction takes polynomial time and has polynomial bit length: it creates~${n}$ credentials and copies each input integer into two cost fields.
Computing and representing the target value~${X/2}$ also takes polynomial time and space.

\textbf{Correctness.}
For any subset of credentials~${S\subseteq C}$, these assignments give
\[
\wlk(S)=\sum_{i:\,c_i\in S}x_i,
\qquad
\wls(C\setminus S)=X-\sum_{i:\,c_i\in S}x_i.
\]
Therefore, each choice of~${S}$ divides the input integers into two groups.
By Theorem~\ref{thm:exact_t_star}, the quantity being minimized is the larger of the two groups' sums.
\begin{equation}
\label{eq:partition_objective}
t^*(C)
=
\min_{S\subseteq C}
\max\Big(
\textstyle\sum_{i:\,c_i\in S}x_i,\,
X-\sum_{i:\,c_i\in S}x_i
\Big).
\end{equation}

The two sums always add up to~${X}$.
Therefore, at least one of them must be at least~${X/2}$.
This holds for every choice of~${S}$, so
\begin{equation}
\label{eq:partition_lower_bound}
t^*(C)\ge X/2.
\end{equation}

First, suppose that the {Partition} instance has a solution~${I}$.
Choose the corresponding credential subset~${S=\{c_i:i\in I\}}$.
For this choice, both sums are~${X/2}$, so their maximum is~${X/2}$.
Evaluating the objective in Equation~\ref{eq:partition_objective} at this subset gives~${t^*(C)\le X/2}$.
Together with the lower bound in Equation~\ref{eq:partition_lower_bound}, this gives~${t^*(C)=X/2}$.

Now suppose that the {Partition} instance has no solution.
For every subset~${S}$, the two sums are not equal.
Since they add up to~${X}$, the larger sum must then be strictly greater than~${X/2}$.
Every candidate in the finite minimization in Equation~\ref{eq:partition_objective} is therefore strictly greater than~${X/2}$, giving~${t^*(C)>X/2}$.

We showed that
\begin{multline*}
t^*(C)=X/2\quad\leftrightarrow\quad\text{{Partition} instance has a solution}.
\end{multline*}

\textbf{Conclusion.}
A polynomial-time algorithm for computing~${t^*(C)}$ would yield a polynomial-time algorithm for {Partition}:
construct~${C}$, compute~${t^*(C)}$, and compare it with~${X/2}$.
Therefore, computing~${t^*(C)}$ is NP-hard.
\end{proof}


\subsection{Constructing an Optimal Mechanism}
\label{subsec:balanced_construction}

The hardness result concerns the optimal security level.
We now show how to construct a mechanism with the optimal security level directly from the costs.
Return to the two attacks associated with a set~${S}$: accepting it permits an extended-leak attack on~${S}$, while rejecting it permits an extended-loss attack on~${C\setminus S}$.
We construct a mechanism that accepts~${S}$ exactly when the first attack is at least as expensive as the second.
This results in an optimal mechanism without the need to compute~${t^*(C)}$:

\begin{theorem}[Polynomial-time construction of an optimal mechanism]
\label{cor:balanced_mechanism}
Let~$C$ be a credential set and let~$S\subseteq C$ be a subset of credentials. 
Define
\begin{equation}
\label{eq:balanced_acceptance}
\begin{aligned}
&M_{\mathrm{bal}}(S)=1\iff \wlk(S)\ge\wls(C\setminus S)\\
&\qquad\iff \sum_{c\in S}\bigl(\wlk(c)+\wls(c)\bigr)\ge\wls(C).
\end{aligned}
\end{equation}
Then~${M_{\mathrm{bal}}}$ is an authentication mechanism with~${t(M_{\mathrm{bal}})=t^*(C)}$.
Its construction and evaluation take~${O(n)}$ time, with polynomial bit complexity.
\end{theorem}

We call such mechanisms \emph{weighted-threshold mechanisms}.
A weighted-threshold mechanism assigns positive weights to credentials and accepts a set if and only if its total weight is at least a fixed cutoff.
Here,~${M_{\mathrm{bal}}}$ is a weighted-threshold mechanism with credential weights~${\wlk(c)+\wls(c)}$ and cutoff~${\wls(C)}$.
At authentication, the mechanism sums the weights of the presented credentials and compares the sum with the cutoff.

\begin{proof}[Proof of Theorem~\ref{cor:balanced_mechanism}]
Let~$C$ be a set of~$n$ credentials with extended-loss costs~${\wls(\cdot)}$ and extended-leak costs~${\wlk(\cdot)}$.
We first show that the two accepting conditions are equivalent, and then show that~${M_{\mathrm{bal}}}$ is an authentication mechanism, then prove its optimality, and finally establish the construction and evaluation bounds.

\textbf{Equivalent acceptance conditions.}
Let~${S\subseteq C}$ be any subset of credentials.
Since the loss cost of a set is the sum of its credential costs,
removing~${S}$ from~${C}$ subtracts exactly~${\wls(S)}$ from the total:
${\wls(C\setminus S)=\wls(C)-\wls(S)}$.
Substituting this identity into the first acceptance condition in Equation~\ref{eq:balanced_acceptance} and rearranging, we obtain
\[
\begin{aligned}
M_{\mathrm{bal}}(S)=1
&\iff \wlk(S)\ge\wls(C)-\wls(S)\\
&\iff \wlk(S)+\wls(S)\ge\wls(C)\\
&\iff \sum_{c\in S}\bigl(\wlk(c)+\wls(c)\bigr)\ge\wls(C).
\end{aligned}
\]
Thus the two acceptance conditions are equivalent.

\textbf{\boldmath${M_{\mathrm{bal}}}$ is a mechanism.}
Each weight~${\wlk(c)+\wls(c)}$ in Equation~\ref{eq:balanced_acceptance} is positive.
Consequently, adding credentials to an accepted set cannot decrease its total weight or make it fall below~${\wls(C)}$.
This proves that~${M_{\mathrm{bal}}}$ is monotone.
It is also non-constant: the empty set has weight~${0<\wls(C)}$ so~${M_{\mathrm{bal}}}$ rejects it, whereas~${C}$ has weight~${\wlk(C)+\wls(C)>\wls(C)}$ and~${M_{\mathrm{bal}}}$ accepts it.
Therefore~${M_{\mathrm{bal}}}$ is an authentication mechanism.

\textbf{\boldmath$t(M_{\mathrm{bal}})$ is optimal.}
To show that~${M_{\mathrm{bal}}}$ achieves the optimal security level~${t^*(C)}$, we prove that both leak-security and loss-security are at least~${t^*(C)}$.
First, we notice a consequence of Theorem~\ref{thm:exact_t_star} that we will use for both security bounds.
Equation~\ref{eq:t_star_definition} expresses~${t^*(C)}$ as a minimum over all credential subsets.
Every quantity in that minimum is therefore at least~${t^*(C)}$, so for every~${S\subseteq C}$,
\begin{equation}
\label{eq:balanced_subset_bound}
\max\bigl(\wlk(S),\wls(C\setminus S)\bigr)\ge t^*(C).
\end{equation}
Consider any subset of credentials~${S}$.

\emph{Leak-security.}
If~${M_{\mathrm{bal}}}$ accepts~${S}$, the acceptance rule gives~${\wlk(S)\ge\wls(C\setminus S)}$, so the maximum in Equation~\ref{eq:balanced_subset_bound} equals~${\wlk(S)}$.
It follows that
\begin{equation}
\label{eq:balanced_accepted_leak}
\wlk(S)
=\max\bigl(\wlk(S),\wls(C\setminus S)\bigr)
\ge t^*(C).
\end{equation}
In particular, Equation~\ref{eq:balanced_accepted_leak} holds for every minimal accepted set.
By Definition~\ref{def:leak_loss_security}, leak-security is the minimum leak cost of these sets.
Taking this minimum therefore gives
\begin{equation}
\label{eq:balanced_leak_security}
\leaksec(M_{\mathrm{bal}})\ge t^*(C).
\end{equation}

\emph{Loss-security.}
If instead~${M_{\mathrm{bal}}}$ rejects~${S}$,
the acceptance condition fails, so~${\wlk(S)<\wls(C\setminus S)}$.
Therefore, in Equation~\ref{eq:balanced_subset_bound} the second argument is the larger one, and hence
\begin{equation}
\label{eq:balanced_rejected_complement}
\wls(C\setminus S)
=\max\bigl(\wlk(S),\wls(C\setminus S)\bigr)
\ge t^*(C).
\end{equation}

To relate Equation~\ref{eq:balanced_rejected_complement} to loss-security, let~${H\subseteq C}$ be any hitting set of the minimal accepted sets.
By definition of a hitting set,~${H}$ intersects every minimal accepted set.
We show that~${M_{\mathrm{bal}}}$ rejects~${C\setminus H}$.
Indeed, if it accepted~${C\setminus H}$, then this finite set would contain a minimal accepted set~${e}$.
But~${e\subseteq C\setminus H}$ means~${e\cap H=\emptyset}$, contradicting the choice of~${H}$ as a hitting set.

Therefore, if we choose~${S=C\setminus H}$ and apply Equation~\ref{eq:balanced_rejected_complement}, we get~${\wls(H)\ge t^*(C)}$.
This holds for every hitting set~${H}$.
Taking the minimum over these sets, as in Definition~\ref{def:leak_loss_security}, gives
\begin{equation}
\label{eq:balanced_loss_security}
\losssec(M_{\mathrm{bal}})\ge t^*(C).
\end{equation}

By Corollary~\ref{cor:secureMechAttackBudget}, the security level is the smaller of leak-security and loss-security.
Equations~\ref{eq:balanced_leak_security} and~\ref{eq:balanced_loss_security} therefore imply
\[
t(M_{\mathrm{bal}})
=\min\bigl(\leaksec(M_{\mathrm{bal}}),\losssec(M_{\mathrm{bal}})\bigr)
\ge t^*(C).
\]
Since~$t^*(C)$ is the maximum security level that any mechanism can achieve, including~${M_{\mathrm{bal}}}$, we get~${t(M_{\mathrm{bal}})\le t^*(C)}$.
Combining the two inequalities proves~${t(M_{\mathrm{bal}})=t^*(C)}$.

\textbf{Construction and evaluation.}
Equation~\ref{eq:balanced_acceptance} gives a mechanism that decides based only on the attack costs.
To construct it, compute one weight~${\wlk(c)+\wls(c)}$ for each of the~${n}$ credentials and sum the loss costs to obtain the cutoff~${\wls(C)}$.
These computations take~${O(n)}$ time.
To evaluate the mechanism on a given set~${S}$, the mechanism sums~$S$'s weights and compares the result with the stored cutoff.
Since~${|S|\le n}$, evaluation also takes~${O(n)}$ time.
All weights, partial sums, and the cutoff have polynomial bit length, so construction and evaluation also take polynomial time in the binary input length.
\end{proof}

Deciding whether a given credential set is accepted takes~${O(n)}$ time.
Given a mechanism~${M}$, the construction also yields a hardness result for computing a given mechanism's security level~${t(M)}$: it is NP-hard to compute~${t(M)}$.

\begin{corollary}[Hardness of evaluating mechanism security]
\label{cor:weighted_security_np_hard}
Given a weighted-threshold mechanism~${M}$ specified by positive integer weights and a positive integer cutoff, together with positive integer extended-loss and extended-leak costs, computing~${t(M)}$ is NP-hard.
This holds even when~${M}$ is optimal for the supplied costs.
\end{corollary}

\begin{proof}
Given an integer-cost instance of the optimal-security problem, construct~${M_{\mathrm{bal}}}$ by Theorem~\ref{cor:balanced_mechanism}.
Its weights~${\wlk(c)+\wls(c)}$ and cutoff~${\wls(C)}$ are positive integers with polynomial encoding length, and the construction takes polynomial time.
Since~${t(M_{\mathrm{bal}})=t^*(C)}$, an algorithm computing~${t(M_{\mathrm{bal}})}$ would compute the optimal security level, which is NP-hard by Theorem~\ref{thm:partition_hard}.
\end{proof}

We prove that even if the mechanism is given explicitly as a DNF formula, computing its security level is NP-hard.
The proof is in Appendix~\ref{subsec:attack_np_hard}.

In Example~\ref{ex:running},~${M_{\mathrm{bal}}}$ assigns weight~${18}$ to~${c_1}$ and~${c_2}$ and weight~${4}$ to~${c_3}$ and~${c_4}$, with cutoff~${22}$.
It coincides with~${M^*}$: both require at least two credentials, including at least one strong credential.
Table~\ref{tab:running_security} compares the mechanisms.
The two-of-three rule over~$\{c_1, c_2, c_3\}$ also attains~${11}$ but rejects~${\{c_1,c_4\}}$, so optimal mechanisms need not be unique.

\begin{table}[t]
\centering
\caption{Leak, loss, and overall security in Example~\ref{ex:running}.}
\label{tab:running_security}
\begin{tabular}{@{}lrrr@{}}
\toprule
Mechanism & Leak & Loss & Security \\
\midrule
Strong credential $c_1$ & 9 & 9 & 9 \\
Any 2 of all 4 & 4 & 13 & 4 \\
Any 3 of all 4 & 13 & 4 & 4 \\
Any 2 of $\{c_1,c_2,c_3\}$ & 11 & 11 & 11 \\
$M_{\mathrm{bal}}$ & 11 & 13 & 11 \\
\bottomrule
\end{tabular}
\end{table}

\paragraph{Uniform-cost consequence}
Suppose all~${n}$ credentials have the same extended-loss cost and extended-leak cost~${w}$, where~${w>0}$.
Then~${M_{\mathrm{bal}}}$ assigns every credential weight~${2w}$ and uses cutoff~${nw}$, so it requires at least~${\lceil n/2\rceil}$ credentials.
Splitting the credentials as evenly as possible minimizes the larger side cost, so Theorem~\ref{thm:exact_t_star} gives
\[
t^*(C)=w\min_{j=0,\ldots,n}\max(j,n-j)=w\lceil n/2\rceil.
\]
Appendix~\ref{subsec:cap} gives a heterogeneous-cost bound: no mechanism is secure if the attacker can separately afford extended-leak and extended-loss attacks on every set of~${\lceil n/2\rceil}$ credentials.
That bound can exceed~${t^*(C)}$.

\section{Computing Security Levels}
\label{sec:hardness}

We compute the security level achieved by an optimal mechanism for a given set of credentials. 
Knowing this value lets us compare the security achieved with different credential sets.
First, we give an exact pseudo-polynomial dynamic program for integer costs~(\S\ref{subsec:partition_hardness}).
Then, we round the leak costs to obtain a fully polynomial-time approximation scheme for rational costs~(\S\ref{subsec:security_approximation}).

\subsection{Exact Computation for Integer Costs}
\label{subsec:partition_hardness}

For integer costs, we compute the optimal security level exactly using a table indexed by total leak cost.
We adapt the technique of Horowitz and Sahni~\cite{horowitz_sahni_1976}.
We first explain which information the table retains, then describe the algorithm and prove its correctness and complexity bounds.

Let~${n\ge1}$ be the number of credentials, and write the credential set as~${C=\{c_1,\dots,c_n\}}$ in any fixed order.
For each index~${i\in\{1,\dots,n\}}$, credential~${c_i}$ has an extended-loss cost~${\wls(c_i)}$ and an extended-leak cost~${\wlk(c_i)}$.
Both costs are positive integers.
Let~${W=\wlk(C)}$ be the total leak cost.
Then for every subset~$S\subseteq C$, its leak cost~$\wlk(S)$ is an integer between~${0}$ and~${W}$.

Recall from Equation~\ref{eq:t_star_definition} that the highest security level achievable on~${C}$ is
\[
t^*(C)=\min_{S\subseteq C}\max\bigl(\wlk(S),\wls(C)-\wls(S)\bigr).
\]
Let~${v\in\{0,\dots,W\}}$ denote a target leak cost, and consider all subsets~${S}$ with~${\wlk(S)=v}$.
For each such subset, the objective is~${\max(v,\wls(C)-\wls(S))}$.
The first argument of this maximum is fixed at~${v}$.
Increasing~${\wls(S)}$ decreases the second argument, the loss cost of the complement~${C\setminus S}$.
Thus, among subsets~${S}$ with~${\wlk(S)=v}$, any subset maximizing~${\wls(S)}$ also minimizes~${\max(v,\wls(C)-\wls(S))}$.
Our dynamic program processes the credentials one at a time, storing the largest loss-cost sum attainable for each target leak cost.

\subsubsection{Algorithm}
\label{subsubsec:pseudo_poly_algorithm}
We present a dynamic program that initializes a table, updates it for each credential, and scans the final row to obtain the optimal security level.

\textbf{Input.}
The input consists of~${n\ge1}$ credentials~${C=\{c_1,\dots,c_n\}}$ and their extended-loss and extended-leak cost pairs~${(\wls(c_i),\wlk(c_i))}$, with both costs positive integers encoded in binary.

\textbf{Table structure.}
The algorithm uses a table with~${n+1}$ rows and~${W+1}$ columns.
Row~${i\in\{0,\dots,n\}}$ considers subsets of the first~${i}$ credentials, and column~${v\in\{0,\dots,W\}}$ corresponds to target leak cost~${v}$.
For each row~${i}$ and column~${v}$, let~${D_i[v]}$ record the largest loss-cost sum of a subset of the first~${i}$ credentials whose leak cost is exactly~${v}$.
If no such subset exists, we mark the entry with~${-\infty}$, a symbol treated as smaller than every finite value.
Formally, taking the maximum over an empty family of subsets to be~${-\infty}$, we define
\begin{equation}
\label{eq:pseudo_poly_state}
D_i[v]
=\max_{\substack{S\subseteq\{c_1,\dots,c_i\}\\\wlk(S)=v}}\wls(S),
\end{equation}
where~${\{c_1,\dots,c_i\}}$ is empty when~${i=0}$.

\textbf{Initialization.}
Before processing any credentials, the only available subset is the empty set.
Its leak and loss costs are both zero, so the initial row is
\begin{equation}
\label{eq:pseudo_poly_initialization}
D_0[v]=
\begin{cases}
0, & v=0,\\
-\infty, & 1\le v\le W.
\end{cases}
\end{equation}

\textbf{Recurrence.}
For each~${i=1,\dots,n}$, we compute row~${i}$ from row~${i-1}$ by considering the next credential,~${c_i}$.
We fill every column~${v\in\{0,\dots,W\}}$ before moving to the next row.
An entry whose leak-cost index is outside~${0,\dots,W}$ also represents an impossible choice and is treated as~${-\infty}$.
Adding a finite cost to~${-\infty}$ leaves it equal to~${-\infty}$.

Fix a target leak cost~${v}$.
Every subset of~${\{c_1,\dots,c_i\}}$ with this leak cost either excludes~${c_i}$ or includes it.

First, suppose the subset excludes~${c_i}$.
It then uses only the first~${i-1}$ credentials and must still have leak cost~${v}$.
The preceding row already stores the largest loss-cost sum for such a subset in~${D_{i-1}[v]}$.
This is the candidate value when~${c_i}$ is excluded.

Next, suppose the subset includes~${c_i}$.
Credential~${c_i}$ contributes~${\wlk(c_i)}$ to the target leak cost~${v}$.
The other selected credentials must therefore have total leak cost~${v-\wlk(c_i)}$ and come from the first~${i-1}$ credentials.
Their largest loss-cost sum is stored in~${D_{i-1}[v-\wlk(c_i)]}$.
Adding~${c_i}$ increases this sum by~${\wls(c_i)}$.
The largest possible loss-cost sum in this second case is thus~${D_{i-1}[v-\wlk(c_i)]+\wls(c_i)}$.
If~${v<\wlk(c_i)}$, or no earlier subset has the required leak cost, this candidate is~${-\infty}$.

Taking the better of the two cases gives
\begin{equation}
\label{eq:pseudo_poly_recurrence}
\begin{aligned}
D_i[v]=\max\bigl\{&D_{i-1}[v],\\
&D_{i-1}[v-\wlk(c_i)]+\wls(c_i)\bigr\}.
\end{aligned}
\end{equation}
Thus an impossible case contributes~${-\infty}$, and the entry remains~${-\infty}$ if neither case is possible.

\textbf{Recovering the optimal security level.}
After processing all~${n}$ credentials, row~${n}$ accounts for subsets of the full credential set~${C}$.
We scan the leak costs~${v\in\{0,\dots,W\}}$ in the final row, skipping entries equal to~${-\infty}$, since no subset attains those leak costs.
For each attainable leak cost~${v}$, the smallest complementary loss cost is~${\wls(C)-D_n[v]}$.
Taking the larger of~${v}$ and~${\wls(C)-D_n[v]}$ for every~$v$, and then minimizing over all attainable leak costs gives:
\begin{equation}
\label{eq:pseudo_poly_optimum}
t^*(C)=\min_{v:\,D_n[v]>-\infty}\max\bigl(v,\wls(C)-D_n[v]\bigr).
\end{equation}

In Example~\ref{ex:running},~${W=22}$ and~${D_4[11]=11}$, attained by~${S=\{c_1,c_3\}}$.
Equation~\ref{eq:pseudo_poly_optimum} therefore returns~${\max(11,22-11)=11}$, matching the optimal security level.

\subsubsection{Correctness and complexity}
We now prove that the dynamic program computes~${t^*(C)}$ exactly.
We then analyze its running time, storage requirements, and bit complexity.
\begin{proposition}[Exact pseudo-polynomial algorithm]
\label{prop:pseudo_poly}
Let~$C$ be a set of~${n\ge1}$ credentials with positive integer loss and leak costs.
Let~${W=\wlk(C)}$ be the total leak cost and~${L}$ the total bit length of the binary-encoded list of loss and leak costs.
The dynamic program in Section~\ref{subsubsec:pseudo_poly_algorithm} computes~${t^*(C)}$ using~${O(n W)}$ arithmetic operations and~${O(W)}$ storage cells.
Each stored integer has~${O(L)}$ bits, and the bit running time is polynomial in~${L}$ and~${W}$.
\end{proposition}

\begin{proof}
    We prove correctness then complexity.

\textbf{Correctness.}
We prove by induction on~${i}$ that the computed entries satisfy Equation~\ref{eq:pseudo_poly_state} for every~${v\in\{0,\dots,W\}}$.

\emph{Base case (${i=0}$).}
With no credentials processed, the only subset is the empty set, whose leak and loss costs are both zero.
Hence the required maximum is~${0}$ when~${v=0}$ and~${-\infty}$ otherwise, exactly as in Equation~\ref{eq:pseudo_poly_initialization}.

\emph{Induction hypothesis.}
Fix~${i\in\{1,\dots,n\}}$ and assume that every entry~${D_{i-1}[u]}$, for~${u\in\{0,\dots,W\}}$, satisfies Equation~\ref{eq:pseudo_poly_state}.
Thus each entry is the maximum loss-cost sum among subsets of the first~${i-1}$ credentials with leak cost~${u}$, or~${-\infty}$ if no such subset exists.

\emph{Inductive step.}
Let~${v\in\{0,\dots,W\}}$.
By the induction hypothesis, each finite value on the right-hand side in Equation~\ref{eq:pseudo_poly_recurrence} is attained by a subset of the first~${i}$ credentials with leak cost~${v}$.
For the first value, a subset attaining~${D_{i-1}[v]}$ suffices.
For the second, we add~${c_i}$ to a subset attaining~${D_{i-1}[v-\wlk(c_i)]}$.
Conversely, let~${S\subseteq\{c_1,\dots,c_i\}}$ have leak cost~${v}$.
If~${c_i\notin S}$, the induction hypothesis gives~${\wls(S)\le D_{i-1}[v]}$.
If~${c_i\in S}$, applying it to~${S\setminus\{c_i\}}$ gives~${\wls(S)\le D_{i-1}[v-\wlk(c_i)]+\wls(c_i)}$.
Thus the recurrence computes exactly the required maximum.
If no such subset exists, both candidates are~${-\infty}$.
This proves Equation~\ref{eq:pseudo_poly_state} for row~${i}$ and completes the induction.

After all~${n}$ credentials have been processed, fix an attainable leak cost~${v}$, so that~${D_n[v]>-\infty}$.
By Equation~\ref{eq:pseudo_poly_state}, every subset~${S\subseteq C}$ with~${\wlk(S)=v}$ satisfies~${\wls(S)\le D_n[v]}$, and some such subset attains equality.
Consequently, the smallest objective value among these subsets is~${\max(v,\wls(C)-D_n[v])}$.
Since every subset of~${C}$ has an attainable leak cost, minimizing over all such costs gives the minimum in Equation~\ref{eq:t_star_definition}, proving Equation~\ref{eq:pseudo_poly_optimum}.

\textbf{Running time and space.}
Initializing the table takes~${O(W)}$ time.
We then compute~${n}$ rows of~${O(W)}$ entries each.
Each entry is computed in constant time by Equation~\ref{eq:pseudo_poly_recurrence}.
The final minimum in Equation~\ref{eq:pseudo_poly_optimum} requires one more scan of the~${O(W)}$ entries.
The total running time is thus~${O(n W)}$.
The recurrence uses only the preceding row, so after computing a new row we may discard the older one.
Keeping two rows therefore suffices, using~${O(W)}$ storage cells.

To account for bit complexity, note that every finite entry lies between~${0}$ and~${\wls(C)}$, and every index is at most~${W=\wlk(C)}$.
These sums of input costs have~${O(L)}$ bits, and an unreachable entry needs only a flag.
Thus the storage is~${O(WL)}$ bits.
All operations are performed on~${O(L)}$-bit integers, so the bit running time is polynomial in~${L}$ and~${W}$.
\end{proof}


Thus, the optimal security level can be computed exactly in time linear in the total leak cost~${W}$, which is practical when the costs are small integers.
However,~${W}$ can be exponential in the input length, and rational costs must first be scaled to integers, which can enlarge~${W}$ even further.
We therefore give up exactness to obtain a running time polynomial in the input length.

\subsection{Approximation with a Prescribed Accuracy}
\label{subsec:security_approximation}
The exact algorithm above indexes its table by integer leak costs, and its running time depends on their total~${W}$.
We address this by grouping nearby leak costs together~\cite{horowitz_sahni_1976}: round each leak cost up to a multiple of a common unit and index the table by the number of units.
A larger unit gives fewer indices but more rounding error.

Let~$C$ be a set of~${n\ge1}$ credentials with positive rational extended-loss and extended-leak costs, and let~${0<\varepsilon\le1}$ be rational.
We compute an upper estimate~${\hat t}$ satisfying~${t^*(C)\le\hat t\le(1+\varepsilon)t^*(C)}$.
The algorithm below is a \emph{fully polynomial-time approximation scheme} (FPTAS): it approximates~${t^*(C)}$ within relative error~${\varepsilon}$ in time polynomial in the binary input length and~${1/\varepsilon}$.


\subsubsection{Algorithm}
\label{subsubsec:fptas_algorithm}
We first estimate the optimum to choose a rounding unit, then round the leak costs, restrict the index range, and run the dynamic program from Proposition~\ref{prop:pseudo_poly} with rounded indices.

\textbf{A scale for rounding.}
We use a constant-factor estimate that depends on the credentials' extended loss and leak costs.
Assign each credential to the leak or loss side according to which cost is smaller:
\begin{equation}
\label{eq:fptas_initial_split}
\begin{aligned}
S_0&:=\{c\in C:\wlk(c)\le\wls(c)\},\\
T_0&:=\max\bigl(\wlk(S_0),\wls(C\setminus S_0)\bigr).
\end{aligned}
\end{equation}
We use~$T_0$ to set the rounding unit.

\textbf{Rounding the leak costs.}
Rounding each credential's leak cost up by less than a positive number~${\delta}$ increases any subset's leak cost by less than~${n\delta}$, since a subset contains at most~${n}$ credentials.
We want this error to be at most~${\varepsilon t^*(C)}$.
We cannot set~${\delta}$ in terms of~${t^*(C)}$ directly since~$t^*(C)$ is the unknown value we seek to approximate, so we use~${T_0}$ instead and define
\begin{equation}
\label{eq:fptas_unit}
\delta:=\frac{\varepsilon T_0}{2n}.
\end{equation}

For each credential, define its integer index increment and rounded leak cost by
\[
k_i:=\left\lceil\frac{\wlk(c_i)}{\delta}\right\rceil,
\qquad
\bar w_{\leak}(c_i):=\delta k_i.
\]
Rounding up never decreases a subset's leak cost and leaves its complement's loss cost unchanged.
Thus the maximum of these two costs cannot decrease.

\textbf{Truncating the table.}
Rounding alone is not enough since an individual cost can still be arbitrarily large relative to~${\delta}$.
We therefore keep only indices~${0,\dots,K}$, where~${K:=\lceil 2n/\varepsilon\rceil+n}$.
We will show that these indices suffice to represent an optimal split and all its partial subsets.

\textbf{Running the rounded dynamic program.}
We run the dynamic program of Proposition~\ref{prop:pseudo_poly} with the integer indices.
Let~${\bar D_i[v]}$ store the largest loss-cost sum~${\wls(S)}$ among subsets of the first~${i}$ credentials satisfying~${\sum_{c_j\in S}k_j=v}$, or~${-\infty}$ if no such subset exists.
We use the initialization and recurrence in Equations~\ref{eq:pseudo_poly_initialization} and~\ref{eq:pseudo_poly_recurrence}, replacing the leak-cost increment~${\wlk(c_i)}$ by~${k_i}$ and keeping only indices~${0,\dots,K}$.
The recurrence still adds the original rational loss cost~${\wls(c_i)}$ when including a credential.
After processing all credentials, we convert each index back to a rounded leak cost by multiplying it by~${\delta}$ and report
\[
\hat t=\min_{\substack{0\le v\le K\\\bar D_n[v]>-\infty}}
\max\bigl(\delta v,\wls(C)-\bar D_n[v]\bigr).
\]
For each retained index~${v}$ with a finite entry, we call~${\max\bigl(\delta v,\wls(C)-\bar D_n[v]\bigr)}$ the \emph{candidate at~${v}$}, so~${\hat t}$ is the smallest candidate.

\subsubsection{Correctness and complexity}

We now prove the approximation guarantee then analyze the algorithm's running time, storage requirements, and bit complexity.
\begin{proposition}[FPTAS for the optimal security level]
\label{prop:fptas}
Let~$C$ be a set of~${n\ge1}$ credentials with positive rational extended-loss and extended-leak costs, and let~${0<\varepsilon\le1}$ be rational.
The algorithm in Section~\ref{subsubsec:fptas_algorithm} computes a value~${\hat t}$ satisfying
\[
t^*(C)\le\hat t\le(1+\varepsilon)t^*(C).
\]
The algorithm uses~${O(n^2/\varepsilon)}$ arithmetic operations.
The bit running time is polynomial in the input length and~${1/\varepsilon}$.
\end{proposition}

\begin{proof}[Proof of Proposition~\ref{prop:fptas}]
We first show that~${T_0}$ is within a factor of two of~${t^*(C)}$, so that the rounding error is at most~${\varepsilon t^*(C)}$ and the optimal subset fits within the retained indices.
Then we derive the two-sided approximation guarantee and account for the running time.

\textbf{Bounds on the rounding scale.}
The set~${S_0}$ from Equation~\ref{eq:fptas_initial_split} defines a particular credential split, so~${t^*(C)\le T_0}$.
Also,
\begin{align*}
    T_0 &\le \wlk(S_0)+\wls(C\setminus S_0)\\
    &= \sum_{c\in C}\min(\wls(c),\wlk(c)) \;\le\; 2\,t^*(C).
\end{align*}
The equality holds because each credential contributes its cheaper cost by the definition of~$S_0$.
The final inequality holds because, for an optimal split, each side costs at most~${t^*(C)}$, while each credential contributes at least its cheaper cost to the sum of the two side costs.
Since~${t^*(C)>0}$ by Theorem~\ref{thm:exact_t_star}, ${T_0}$ satisfies
\begin{equation}
\label{eq:fptas_scale_bounds}
0<t^*(C)\le T_0\le2t^*(C).
\end{equation}

\textbf{Rounding error.}
Combining Equation~\ref{eq:fptas_unit} and Equation~\ref{eq:fptas_scale_bounds}, we get
\[
n\delta=\frac{\varepsilon T_0}{2}\le\frac{\varepsilon\cdot2t^*(C)}{2}=\varepsilon t^*(C).
\]

The ceiling in the definition of~${k_i}$ ensures that~${0\le\bar w_{\leak}(c_i)-\wlk(c_i)<\delta}$.
Writing~${\bar w_{\leak}(S):=\sum_{c_i\in S}\bar w_{\leak}(c_i)}$, we obtain, for every subset~${S\subseteq C}$,
\begin{equation}
\label{eq:fptas_rounding_error}
0\le\bar w_{\leak}(S)-\wlk(S)
\le n\delta=\frac{\varepsilon T_0}{2}.
\end{equation}

\textbf{Bounding the table size.}
Let~${S^*\subseteq C}$ attain the minimum in Equation~\ref{eq:t_star_definition}.
The maximum of the leak cost of~${S^*}$ and the loss cost of~${C\setminus S^*}$ equals~${t^*(C)}$, so neither cost exceeds~${t^*(C)}$.
Its leak cost satisfies~${\wlk(S^*)\le t^*(C)\le T_0}$ by Equation~\ref{eq:fptas_scale_bounds}, and Equation~\ref{eq:fptas_rounding_error} gives~${\bar w_{\leak}(S^*)\le\wlk(S^*)+n\delta\le T_0+n\delta}$.
Dividing by~${\delta}$ and substituting Equation~\ref{eq:fptas_unit},
\[
\sum_{c_i\in S^*}k_i
=\frac{\bar w_{\leak}(S^*)}{\delta}
\le\frac{T_0}{\delta}+n
=\frac{2n}{\varepsilon}+n
\le K.
\]
Therefore,~${S^*}$ has index at most~${K}$.
All~${k_i}$ are positive, so every partial subset~${S^*\cap\{c_1,\dots,c_i\}}$ also has index at most~${K}$.
Thus discarding indices above~${K}$ at each step does not exclude~${S^*}$ from the subsets considered by the dynamic program.
A credential with~${k_i>K}$ cannot be included on the leak side of any retained split, since any subset containing it has total index above~${K}$.
Such a credential cannot belong to~${S^*}$.
It remains in the instance: in every retained split it lies in the complement, and its loss cost is counted through the~${\wls(C)}$ term of the objective.

\textbf{Correctness of the rounded dynamic program.}
The indices~${k_i}$ are positive integers, and the correctness argument in Proposition~\ref{prop:pseudo_poly} uses only exact additions and comparisons of table values, so it applies verbatim with~${k_i}$ in place of~${\wlk(c_i)}$ and rational loss costs.
Moreover, every subset with index at most~${K}$ has all its partial indices at most~${K}$, so truncating the table preserves the stated maximization property.

\textbf{Approximation guarantee.} 
We prove the lower then the upper bounds.
\emph{Lower bound:~${\hat t\ge t^*(C)}$.}
For every finite final entry~${\bar D_n[v]}$, there exists a subset~${S_v\subseteq C}$ with index~${v}$ and~${\wls(S_v)=\bar D_n[v]}$.
Since each leak cost is rounded up, the rounded leak cost of~${S_v}$ satisfies~${\delta v\ge\wlk(S_v)}$.
The loss costs remain exact, so ${\wls(C)-\bar D_n[v]=\wls(C)-\wls(S_v)=\wls(C\setminus S_v)}$.
Thus the candidate at~${v}$ replaces the true leak cost of~${S_v}$ by a value at least as large and keeps the complementary loss cost unchanged, so
\begin{align*}
&\max\bigl(\delta v,\wls(C)-\bar D_n[v]\bigr)\\
&\quad\ge\max\bigl(\wlk(S_v),\wls(C\setminus S_v)\bigr) \ge t^*(C).
\end{align*}
The last inequality holds because~${t^*(C)}$ is the minimum of the true objective over all subsets of~${C}$.
The empty set gives~${\bar D_n[0]=0}$, so at least one retained entry is finite, and taking the minimum over all such entries gives~${\hat t\ge t^*(C)}$.

\emph{Upper bound:~${\hat t\le(1+\varepsilon)t^*(C)}$.}
Let~${v^*:=\sum_{c_i\in S^*}k_i}$ be the index of the optimal subset~${S^*}$.
By the table-size bound,~${v^*\le K}$, so this index is retained, and~${\bar D_n[v^*]\ge\wls(S^*)}$ because~${S^*}$ is a subset with index~${v^*}$.
Since~${\hat t}$ is at most the candidate at~${v^*}$,
\begin{align*}
\hat t
&\le\max\bigl(\delta v^*,\wls(C)-\bar D_n[v^*]\bigr)\\
&\le\max\bigl(\bar w_{\leak}(S^*),\wls(C\setminus S^*)\bigr)\\
&\le\max\bigl(\wlk(S^*)+n\delta,\wls(C\setminus S^*)\bigr)\\
&\le t^*(C)+n\delta\;\le\;(1+\varepsilon)\,t^*(C).
\end{align*}
The second inequality uses~${\delta v^*=\bar w_{\leak}(S^*)}$ and~${\bar D_n[v^*]\ge\wls(S^*)}$, the third is Equation~\ref{eq:fptas_rounding_error}, the fourth holds because the optimality of~${S^*}$ puts both~${\wlk(S^*)}$ and~${\wls(C\setminus S^*)}$ at most~${t^*(C)}$, and the last is the rounding-error bound~${n\delta\le\varepsilon t^*(C)}$.

\textbf{Running time and bit complexity.}
Since~${0<\varepsilon\le1}$, each row contains
\[
K+1=\left\lceil\frac{2n}{\varepsilon}\right\rceil+n+1
=O(n/\varepsilon)
\]
entries.
Each entry requires a constant number of arithmetic operations, so computing all~${n}$ rows takes~${O(n^2/\varepsilon)}$ operations, including preprocessing, initialization, and the final scan.
Keeping only the preceding and current rows uses~${O(n/\varepsilon)}$ storage cells.

For bit complexity, let~${L}$ be the total binary input length, including~${\varepsilon}$.
The product of the input-cost denominators has~${O(L)}$ bits and provides a common denominator for all subset sums.
These sums, and hence the finite table values and~${T_0}$, have exact representations using~${O(L)}$ bits.
The derived quantities~${\delta}$,~${k_i}$,~${K}$, and~${\delta v}$ also have bit lengths polynomial in~${L}$.
Each exact arithmetic, comparison, or rounding operation therefore takes polynomial time in~${L}$, giving total bit running time polynomial in~${L}$ and~${1/\varepsilon}$.
\end{proof}

The estimate is an upper bound on the security level.
Equivalently, the guarantee gives the interval
\[
\frac{\hat t}{1+\varepsilon}\le t^*(C)\le\hat t.
\]
Thus~${M_{\mathrm{bal}}}$ is secure against every budget~${b<\hat t/(1+\varepsilon)}$, while no mechanism is secure against a budget~${b\ge\hat t}$.

\begin{remark}[Complexity of the optimal security level]
\label{cor:t_star_classification}
For integer costs, computing~${t^*(C)}$ is only weakly NP-hard: it admits an exact pseudo-polynomial algorithm (Proposition~\ref{prop:pseudo_poly}) and is thus {not} strongly NP-hard unless~${\mathrm{P}=\mathrm{NP}}$. 
It also admits an FPTAS for rational costs (Proposition~\ref{prop:fptas}).
\end{remark}



\section{Design Under Uncertain Attack Costs}
\label{sec:cost_uncertainty}

The optimal mechanism constructions use the extended-leak and extended-loss costs as inputs.
In practice, however, the designer may have only estimates of these costs.
We show that changing each of these costs by at most a factor of~${\rho>1}$ changes both the optimal security level and the security level of any fixed mechanism by at most the same factor~(\S\ref{subsec:relative_stability}).
Then, we prove that a mechanism optimal for such estimates achieves at least~${1/\rho^2}$ of the optimal security at the true costs, and show that this bound is tight~(\S\ref{subsec:design_regret}).

\subsection{Security Bounds Under Cost Misestimation}
\label{subsec:relative_stability}
We bound how errors in the estimates of extended-leak and extended-loss costs affect both the optimal security level and the security level of a given mechanism.
We consider cost estimates that are off by at most a multiplicative factor~${\rho>1}$; that is, each estimated cost is between~${1/\rho}$ and~${\rho}$ times the true cost.
We denote the cost dependence explicitly as~${t(M;\mathbf{w})}$ and~${t^*(C;\mathbf{w})}$, with~${\mathbf{w}=(\wls,\wlk)\in\mathbb{R}_{>0}^{2n}}$.
The bound rests on two properties of the security levels, which we establish first:
Scaling every cost by a common factor scales both the optimal security level and any mechanism's security level by that factor, and increasing any single cost cannot decrease the security levels.

\begin{proposition}[Scaling and monotonicity in costs]
\label{prop:sens_scale}
For all cost vectors~${\mathbf{w}}$, scalars~${\lambda>0}$, and fixed mechanisms~${M}$:
\begin{align*}
t^*(C;\lambda \mathbf{w})&=\lambda\,t^*(C;\mathbf{w}),\\
t(M;\lambda \mathbf{w})&=\lambda\,t(M;\mathbf{w}).
\end{align*}
Both security levels are non-decreasing in each cost coordinate of~${\mathbf{w}}$.
\end{proposition}

\begin{proof}
Fix the credential set~${C}$, a cost vector~${\mathbf{w}=(\wls,\wlk)}$, a scalar~${\lambda>0}$, and a mechanism~${M}$ on~${C}$.
For any subset of credentials~${S\subseteq C}$, recall that the extended-leak cost~${\wlk(S)}$ is the sum of the coordinates of~${\mathbf{w}}$ corresponding to the extended-leak costs of the credentials in~${S}$.
Similarly, the extended-loss cost~${\wls(C\setminus S)}$ is the sum of the coordinates corresponding to the extended-loss costs of the credentials outside~${S}$.
Replacing~${\mathbf{w}}$ by~${\lambda \mathbf{w}}$ therefore multiplies both sums by~${\lambda}$.

\textbf{\boldmath$t^*(C;\lambda \mathbf{w})=\lambda\,t^*(C;\mathbf{w})$:} By Theorem~\ref{thm:exact_t_star},
\[
t^*(C;\mathbf{w})=\min_{S\subseteq C}\max\bigl(\wlk(S),\wls(C\setminus S)\bigr).
\]
For each subset~${S}$, multiplying both the extended-leak and extended-loss costs by~${\lambda > 0}$ multiplies their maximum by~${\lambda}$.
Taking the minimum over all subsets then multiplies the result by the same factor, proving~${t^*(C;\lambda \mathbf{w})=\lambda\,t^*(C;\mathbf{w})}$.

\textbf{\boldmath$t^*(C;\mathbf{w})$ is non-decreasing:} If a single cost coordinate increases, neither cost decreases for any subset, so none of these maxima decreases.
Their minimum therefore cannot decrease either, proving that~${t^*(C;\mathbf{w})}$ is non-decreasing in each cost coordinate.

\textbf{\boldmath$t(M;\lambda \mathbf{w})=\lambda\,t(M;\mathbf{w})$:} By Corollary~\ref{cor:secureMechAttackBudget} we get
\[
t(M;\mathbf{w})=\min\bigl(\leaksec(M;\mathbf{w}),\losssec(M;\mathbf{w})\bigr).
\]
The leak-security is the minimum extended-leak cost of an accepted set of~${M}$.
The loss-security is the minimum extended-loss cost of a set that intersects every accepted set of~${M}$.
Both families of sets depend only on~${M}$ and therefore do not change when the costs vary.
Each cost we minimize is a sum of coordinates of~${\mathbf{w}}$.
Scaling~${\mathbf{w}}$ by~${\lambda}$ thus scales both minima by~${\lambda}$, and taking the smaller of them gives~${t(M;\lambda \mathbf{w})=\lambda\,t(M;\mathbf{w})}$.

\textbf{\boldmath$t(M;\mathbf{w})$ is non-decreasing:} Increasing a cost coordinate cannot decrease any cost being minimized, so neither minimum, nor the smaller of the two, can decrease, proving that~${t(M;\mathbf{w})}$ is non-decreasing in each cost coordinate.
\end{proof}

With both properties established, we now bound how much the security levels change under cost-estimation errors.
Given~$\rho>1$ and a cost vector~${\mathbf{w}}$, we call a cost vector~${\mathbf{w}'}$ a \emph{${\rho}$-misestimate} of~${\mathbf{w}}$ if for all coordinates~${i\in\{1,2,\ldots, 2n\}}$ we have~${\mathbf{w}_i/\rho \le \mathbf{w}'_i \le \rho\,\mathbf{w}_i}$.
We now combine scaling and monotonicity to show that a ${\rho}$-misestimate of the attack costs changes both security levels by at most a factor of~${\rho}$.

\begin{proposition}[Security bounds under cost misestimation]
\label{prop:sens_relative}
If~${\mathbf{w}'}$ is a ${\rho}$-misestimate of~${\mathbf{w}}$, then for every fixed mechanism~${M}$,
\begin{align*}
\frac{t^*(C;\mathbf{w})}{\rho}&\le t^*(C;\mathbf{w}')\le\rho\,t^*(C;\mathbf{w}),\\
\frac{t(M;\mathbf{w})}{\rho}&\le t(M;\mathbf{w}')\le\rho\,t(M;\mathbf{w}).
\end{align*}
\end{proposition}

\begin{proof}
By the definition of a ${\rho}$-misestimate, ${\mathbf{w}_i/\rho\le \mathbf{w}'_i\le\rho\,\mathbf{w}_i}$ for all~${i\in\{1,2,\ldots,2n\}}$, equivalently,
\begin{equation}
\label{eq:sens_relative_cost_order}
\mathbf{w}/\rho\le \mathbf{w}'\le\rho \mathbf{w}
\qquad\text{coordinatewise}.
\end{equation}
By Proposition~\ref{prop:sens_scale}, increasing a single cost coordinate cannot decrease either security level.
However, the vectors compared in Equation~\ref{eq:sens_relative_cost_order} may differ in all~${2n}$ coordinates.
We therefore show, by changing one coordinate at a time, that replacing a cost vector by one that is at least as large in every coordinate cannot decrease either security level.
Let~${\mathbf{u}}$ and~${\mathbf{v}}$ be cost vectors with~${\mathbf{u}\le\mathbf{v}}$ coordinatewise.
For~${k\in\{0,1,\ldots,2n\}}$, let~${\mathbf{u}^{(k)}}$ be the cost vector whose first~${k}$ coordinates are those of~${\mathbf{v}}$ and whose remaining coordinates are those of~${\mathbf{u}}$, so that~${\mathbf{u}^{(0)}=\mathbf{u}}$ and~${\mathbf{u}^{(2n)}=\mathbf{v}}$.
For~${k\in\{1,2,\ldots,2n\}}$, the vectors~${\mathbf{u}^{(k-1)}}$ and~${\mathbf{u}^{(k)}}$ differ in coordinate~${k}$ alone, which equals~${u_k}$ in~${\mathbf{u}^{(k-1)}}$ and~${v_k\ge u_k}$ in~${\mathbf{u}^{(k)}}$.
Since both security levels are non-decreasing in each cost coordinate by Proposition~\ref{prop:sens_scale}, ${t^*(C;\mathbf{u}^{(k-1)})\le t^*(C;\mathbf{u}^{(k)})}$ and, for the fixed mechanism~${M}$, ${t(M;\mathbf{u}^{(k-1)})\le t(M;\mathbf{u}^{(k)})}$.
Chaining these inequalities over~${k=1,2,\ldots,2n}$ bounds both security levels at~${\mathbf{u}}$ by their values at~${\mathbf{v}}$:
\begin{equation*}
t^*(C;\mathbf{u})\le t^*(C;\mathbf{v})
\quad\text{and}\quad
t(M;\mathbf{u})\le t(M;\mathbf{v}).
\end{equation*}
Applying the bound on the optimal security level to the two inequalities in Equation~\ref{eq:sens_relative_cost_order}, with~${\mathbf{u}=\mathbf{w}/\rho}$ and~${\mathbf{v}=\mathbf{w}'}$ for the left one and~${\mathbf{u}=\mathbf{w}'}$ and~${\mathbf{v}=\rho \mathbf{w}}$ for the right one, gives
\begin{equation}
\label{eq:sens_relative_optimal_order}
t^*(C;\mathbf{w}/\rho)\le t^*(C;\mathbf{w}')\le t^*(C;\rho \mathbf{w}).
\end{equation}
We apply the scaling property of Proposition~\ref{prop:sens_scale} with factors~${1/\rho}$ and~${\rho}$.
This gives
\begin{equation}
\label{eq:sens_relative_optimal_scaling}
\begin{aligned}
t^*(C;\mathbf{w}/\rho)&=\frac{t^*(C;\mathbf{w})}{\rho},\\
t^*(C;\rho \mathbf{w})&=\rho\,t^*(C;\mathbf{w}).
\end{aligned}
\end{equation}
Substituting the identities in Equation~\ref{eq:sens_relative_optimal_scaling} into Equation~\ref{eq:sens_relative_optimal_order} proves the bounds on~${t^*(C;\mathbf{w}')}$.

For the fixed mechanism~${M}$, we apply the bound on~$M$'s security level to Equation~\ref{eq:sens_relative_cost_order} with the same two choices of~${\mathbf{u}}$ and~${\mathbf{v}}$.
By the scaling property of Proposition~\ref{prop:sens_scale} with factors~${1/\rho}$ and~${\rho}$, we get:
\begin{align*}
\frac{t(M;\mathbf{w})}{\rho}
&=t(M;\mathbf{w}/\rho)\le t(M;\mathbf{w}')\\
&\le t(M;\rho \mathbf{w})=\rho\,t(M;\mathbf{w}),
\end{align*}
which proves the bounds for the fixed mechanism.
\end{proof}

\subsection{Security Loss from Cost Misestimation}
\label{subsec:design_regret}

Proposition~\ref{prop:sens_relative} bounds how security levels change between two cost vectors.
We now bound the security obtained when the mechanism is chosen at one vector and used at the other.

\begin{theorem}[Security loss from cost misestimation]
\label{thm:sens_regret}
Let~${\hat{\mathbf{w}}}$ be a ${\rho}$-misestimate of the true cost vector~${\mathbf{w}}$, and let~${\hat M}$ be any mechanism optimal at~${\hat{\mathbf{w}}}$, i.e.,~${t(\hat M;\hat{\mathbf{w}})=t^*(C;\hat{\mathbf{w}})}$. Then
\[
t(\hat M;\mathbf{w}) \;\ge\; \frac{t^*(C;\mathbf{w})}{\rho^{2}}.
\]
The bound is tight: for all~${\rho>1}$ and~${\delta>0}$ there exist credentials, a cost vector~${\mathbf{w}}$ and a ${\rho}$-misestimate~${\hat{\mathbf{w}}}$ of it whose optimal mechanism~${\hat M}$ satisfies~
\[{t(\hat M;\mathbf{w})\le(1+\delta)\,\frac{t^*(C;\mathbf{w})}{\rho^{2}}}.\]
\end{theorem}

\begin{proof}
We first prove the lower bound.
Assume that~${\hat M}$ is an optimal mechanism with the cost vector~${\hat{\mathbf{w}}}$, so~${t(\hat M;\hat{\mathbf{w}})=t^*(C;\hat{\mathbf{w}})}$.
We keep this mechanism fixed and compare its security level at the two cost vectors.
Proposition~\ref{prop:sens_relative} gives~${t(\hat M;\hat{\mathbf{w}})\le\rho\,t(\hat M;\mathbf{w})}$.
Rearranging, and using the optimality of~${\hat M}$ at~${\hat{\mathbf{w}}}$, we get
\begin{equation}
\label{eq:sens_regret_fixed}
t(\hat M;\mathbf{w})\ge\frac{t(\hat M;\hat{\mathbf{w}})}{\rho}
=\frac{t^*(C;\hat{\mathbf{w}})}{\rho}.
\end{equation}
Again by Proposition~\ref{prop:sens_relative}, the optimal security level at~${\hat{\mathbf{w}}}$ is at least~${1/\rho}$ times the optimal security level at~${\mathbf{w}}$, giving 
\begin{equation}
\label{eq:sens_regret_optimal}
t^*(C;\hat{\mathbf{w}})\ge\frac{t^*(C;\mathbf{w})}{\rho}.
\end{equation}
Substituting Equation~\ref{eq:sens_regret_optimal} into Equation~\ref{eq:sens_regret_fixed} gives
\[
t(\hat M;\mathbf{w})\ge\frac{t^*(C;\mathbf{w})}{\rho^{2}}.
\]

To prove tightness, it suffices to construct examples whose achieved fraction of the true optimal security is arbitrarily close to \(1/\rho^{2}\) from above.
Fix~${\rho>1}$ and let~${\delta>0}$ be a positive number that controls how closely the example's security ratio approaches the bound~${1/\rho^{2}}$.
We will use an example with two credentials to show that a ${\rho}$-misestimate can change which mechanism has a higher security level, so that the mechanism optimal at the estimated costs achieves at most a fraction~${(1+\delta)/\rho^{2}}$ of the optimal security at the true costs.
We first show that if the claim holds for some~${\delta'}$ with~${0<\delta'\le\delta}$, then it holds for~${\delta}$.
Indeed, since~${\delta'\le\delta}$, any~${\mathbf{w}}$,~${\hat{\mathbf{w}}}$ and~${\hat M}$ with~${t(\hat M;\mathbf{w})\le\rho^{-2}(1+\delta')\,t^*(C;\mathbf{w})}$ also satisfy~${t(\hat M;\mathbf{w})\le\rho^{-2}(1+\delta)\,t^*(C;\mathbf{w})}$.
We may therefore take~${\delta<\rho^{2}-1}$, so that~${(1+\delta)/\rho^{2}<1}$.

Let~${C=\{c_1,c_2\}}$.
There are exactly four non-constant monotone mechanisms on~$C$: the mechanism~${M_1}$ that accepts a set if and only if it contains~${c_1}$, the analogous mechanism~${M_2}$ for~${c_2}$, the mechanism~${M_{\land}}$ requiring both credentials, and the mechanism~${M_{\lor}}$ accepting either credential.
To evaluate them, consider any cost vector~${\mathbf{v}}$ under which the extended-loss and extended-leak costs are both~${\alpha}$ for~${c_1}$ and both~${\beta}$ for~${c_2}$.
The cheapest extended-leak and extended-loss attacks against~${M_1}$ each cost~${\alpha}$, and those against~${M_2}$ each cost~${\beta}$.
For~${M_{\land}}$, an extended-leak attack requires both credentials and costs~${\alpha+\beta}$, whereas an extended-loss attack removes the cheaper credential and costs~${\min\{\alpha,\beta\}}$.
For~${M_{\lor}}$, these two attack costs are reversed.
Taking the smaller attack cost in each case, as in Corollary~\ref{cor:secureMechAttackBudget}, gives
\begin{equation}
\label{eq:sens_regret_two_credentials}
\begin{aligned}
t(M_1;\mathbf{v})&=\alpha,\qquad t(M_2;\mathbf{v})=\beta,\\
t(M_{\land};\mathbf{v})&=t(M_{\lor};\mathbf{v})=\min\{\alpha,\beta\}.
\end{aligned}
\end{equation}

We choose the true costs~${\mathbf{w}}$ to be
\[
\wls(c_1)=\wlk(c_1)=1,
\quad
\wls(c_2)=\wlk(c_2)=\frac{1+\delta}{\rho^{2}}.
\]
Equation~\ref{eq:sens_regret_two_credentials}, with~${\alpha=1}$ and~${\beta=(1+\delta)/\rho^{2}<1}$, shows that~${M_1}$ has security~${1}$ and each of the other three mechanisms has security~${(1+\delta)/\rho^{2}}$.
Consequently,~${t^*(C;\mathbf{w})=1}$.

We construct~${\hat{\mathbf{w}}}$ by dividing both costs of~${c_1}$ by~${\rho}$ and multiplying both costs of~${c_2}$ by~${\rho}$.
Every coordinate changes by an allowed factor, so~${\hat{\mathbf{w}}}$ is a ${\rho}$-misestimate of~${\mathbf{w}}$.
At~${\hat{\mathbf{w}}}$, the two costs of~${c_1}$ are both~${1/\rho}$, while those of~${c_2}$ are both
\[
\rho\cdot\frac{1+\delta}{\rho^{2}}=\frac{1+\delta}{\rho}>\frac{1}{\rho}.
\]
Apply Equation~\ref{eq:sens_regret_two_credentials} again with~${\alpha=1/\rho}$ and~${\beta=(1+\delta)/\rho}$.
We get that~${M_2}$ has security~${(1+\delta)/\rho}$ and each of the other three mechanisms has security~${1/\rho}$.
Since~${\delta>0}$, the unique optimal mechanism at~${\hat{\mathbf{w}}}$ is~${\hat M=M_2}$.

When we evaluate~$M_2$ at the true costs, Equation~\ref{eq:sens_regret_two_credentials} with~${\mathbf{v}=\mathbf{w}}$,~${\alpha=1}$ and~${\beta=(1+\delta)/\rho^{2}}$ gives~${t(M_2;\mathbf{w})=\beta}$.
Since~${\hat M=M_2}$ and~${t^*(C;\mathbf{w})=1}$, we get
\[
t(\hat M;\mathbf{w})=\frac{1+\delta}{\rho^{2}}
=\frac{(1+\delta)\,t^*(C;\mathbf{w})}{\rho^{2}}.
\]
Thus, for every~${\rho>1}$ there exists a cost vector~${\mathbf{w}}$ and a ${\rho}$-misestimate~${\hat{\mathbf{w}}}$ of it so that the mechanism~${\hat M}$ optimal at~${\hat{\mathbf{w}}}$ achieves, at the true costs, a fraction of the optimal security arbitrarily close to~${1/\rho^{2}}$ from above.
Thus, no larger factor can be guaranteed, proving tightness.
\end{proof}

\section{Conclusion}
\label{sec:conclusion}
We model authentication against an attacker who strategically causes credential loss, leak, and theft within a budget.
For practical-system designers, our framework produces an authentication mechanism given credential attack costs.
The mechanism maximizes the cost of the cheapest successful attack, accounting for both impersonation and lockout.
Computing its security level is NP-hard, yet designers can construct it in~${O(n)}$ time.

To guide credential selection, our security-evaluation algorithms let designers compare the security achievable with different credential sets.
In practice, attack costs are often estimated and not accurate. 
We thus bound the achievable security given the estimated costs.

\bibliographystyle{IEEEtran}
\bibliography{refs}

@article{horowitz_sahni_1976,
  title={Exact and approximate algorithms for scheduling nonidentical processors},
  author={Horowitz, Ellis and Sahni, Sartaj},
  journal={Journal of the ACM},
  volume={23},
  number={2},
  pages={317--327},
  year={1976},
  publisher={ACM}
}

@inproceedings{lopuhaa2023costdamage,
  author    = {Lopuha{\"a}-Zwakenberg, Milan and Stoelinga, Mari{\"e}lle},
  title     = {Cost-Damage Analysis of Attack Trees},
  booktitle = {2023 53rd Annual IEEE/IFIP International Conference on Dependable Systems and Networks (DSN)},
  pages     = {545--558},
  publisher = {IEEE},
  year      = {2023},
  doi       = {10.1109/DSN58367.2023.00057},
  url       = {https://doi.org/10.1109/DSN58367.2023.00057}
}

@book{garey_johnson,
author = {Garey, Michael R. and Johnson, David S.},
title = {Computers and Intractability; A Guide to the Theory of NP-Completeness},
year = {1990},
isbn = {0716710455},
publisher = {W. H. Freeman \& Co.},
address = {USA}
}

@incollection{karp1972reducibility,
  title={Reducibility among combinatorial problems},
  author={Karp, Richard M.},
  booktitle={Complexity of Computer Computations},
  year={1972},
  publisher={Springer}
}

@inproceedings{interactive_auth,
author = {Maram, Deepak and Kelkar, Mahimna and Eyal, Ittay},
title = {Interactive Multi-Credential Authentication},
year = {2024},
isbn = {9798400706363},
publisher = {Association for Computing Machinery},
address = {New York, NY, USA},
url = {https://doi.org/10.1145/3658644.3670378},
doi = {10.1145/3658644.3670378},
booktitle = {Proceedings of the 2024 on ACM SIGSAC Conference on Computer and Communications Security},
pages = {408--422},
numpages = {15},
location = {Salt Lake City, UT, USA},
series = {CCS '24}
}

@inproceedings{walleddesign,
  title={On cryptocurrency wallet design},
  author={Eyal, Ittay},
  booktitle={3rd International Conference on Blockchain Economics, Security and Protocols (Tokenomics 2021)},
  year={2022},
  organization={Schloss Dagstuhl-Leibniz-Zentrum f{\"u}r Informatik}
}

@article{keep_on_rating,
author = {Zimmermann, Verena and Gerber, Nina and Mayer, Peter and Kleboth, Marius and von Preuschen, Alexandra and Schmidt, Konstantin},
address = {Bingley :},
issn = {2056-4961},
journal = {Information and Computer Security},
lccn = {2017208072},
number = {5},
publisher = {Emerald,},
title = {Keep on rating – on the systematic rating and comparison of authentication schemes},
volume = {27},
year = {2019},
month = nov,
}

@InProceedings{MFA,
author="Abhishek, Kumar
and Roshan, Sahana
and Kumar, Prabhat
and Ranjan, Rajeev",
editor="Meghanathan, Natarajan
and Nagamalai, Dhinaharan
and Chaki, Nabendu",
title="A Comprehensive Study on Multifactor Authentication Schemes",
booktitle="Advances in Computing and Information Technology",
year="2013",
publisher="Springer Berlin Heidelberg",
address="Berlin, Heidelberg",
isbn="978-3-642-31552-7",
pages="561--568"
}

@INPROCEEDINGS{SoK_The_Quest_to_Replace_Passwords,
  author={Bonneau, Joseph and Herley, Cormac and van Oorschot, Paul C. and Stajano, Frank},
  booktitle={2012 IEEE Symposium on Security and Privacy}, 
  title={The Quest to Replace Passwords: A Framework for Comparative Evaluation of Web Authentication Schemes}, 
  year={2012},
  volume={},
  number={},
  doi={10.1109/SP.2012.44},
  pages={553--567}
}

@inproceedings{access_graphs,
author = {Hammann, Sven and Radomirovi\'{c}, Sa\v{s}a and Sasse, Ralf and Basin, David},
title = {User Account Access Graphs},
year = {2019},
isbn = {9781450367479},
publisher = {Association for Computing Machinery},
address = {New York, NY, USA},
url = {https://doi.org/10.1145/3319535.3354193},
doi = {10.1145/3319535.3354193},
booktitle = {Proceedings of the 2019 ACM SIGSAC Conference on Computer and Communications Security},
numpages = {18},
location = {London, United Kingdom},
series = {CCS '19},
pages = {1405--1422}
}

@INPROCEEDINGS{Biometric,
  author={Yong Zhu and Tieniu Tan and Yunhong Wang},
  booktitle={Proceedings 15th International Conference on Pattern Recognition. ICPR-2000}, 
  title={Biometric personal identification based on iris patterns}, 
  year={2000},
  volume={2},
  number={},
  doi={10.1109/ICPR.2000.906197},
  pages={801--804}
}

@book{Analysis_of_bool_functions,
  author    = {Ryan O'Donnell},
  title     = {Analysis of {Boolean} Functions},
  publisher = {Cambridge University Press},
  year      = {2014}
}

@techreport{FIDO2,
  author      = {Machani, Salah and Field, Norman},
  title       = "{FIDO} Alliance White Paper: Choosing {FIDO} Authenticators for Enterprise Use Cases",
  institution = "FIDO Alliance",
  type        = {White Paper},
  year        = {2022},
  month       = mar
}

@inproceedings{mouallem2023asynchronous,
      title = {Asynchronous Authentication},
      author = {Marwa Mouallem and Ittay Eyal},
      booktitle = {Proceedings of the 2024 on ACM SIGSAC Conference on Computer and Communications Security},
      year = {2024},
      pages = {3257--3271},
      publisher = {Association for Computing Machinery},
      series = {CCS '24},
      doi = {10.1145/3658644.3670328},
      url = {https://doi.org/10.1145/3658644.3670328},
      eprint = {2312.13967v2},
      note = {Full version: \url{https://arxiv.org/abs/2312.13967v2}},
      archivePrefix = {arXiv},
      primaryClass = {cs.CR}
}

@misc{slip39,
  author       = {{SatoshiLabs}},
  title        = {{SLIP-0039}: Shamir's Secret-Sharing for Mnemonic Codes},
  howpublished = {SatoshiLabs Improvement Proposals},
  year         = {2017},
  note         = {accessed August 2026},
  url          = {https://github.com/satoshilabs/slips/blob/master/slip-0039.md}
}

@misc{apple_recovery_key,
  author       = {{Apple}},
  title        = {Set Up a Recovery Key for Your {Apple} Account},
  howpublished = {Apple Support HT208072},
  year         = {2026},
  note         = {accessed August 2026},
  url          = {https://support.apple.com/en-us/109345}
}

@misc{apple_recovery_contact,
  author       = {{Apple}},
  title        = {Set Up a Recovery Contact for Your {Apple} Account},
  howpublished = {Apple Support},
  year         = {2026},
  note         = {accessed August 2026},
  url          = {https://support.apple.com/en-us/102641}
}

@inproceedings{amft2023mfa_recovery,
  author    = {Amft, Sabrina and H{\"o}ltervennhoff, Sandra and Huaman, Nicolas and Krause, Alexander and Simko, Lucy and Acar, Yasemin and Fahl, Sascha},
  title     = {``We've Disabled {MFA} for You'': An Evaluation of the Security and Usability of Multi-Factor Authentication Recovery Deployments},
  booktitle = {Proceedings of the 2023 ACM SIGSAC Conference on Computer and Communications Security (CCS)},
  year      = {2023}
}

@misc{aws_root_mfa_recovery,
  author       = {{Amazon Web Services}},
  title        = {Recover an {MFA} protected identity in {IAM}},
  howpublished = {\url{https://docs.aws.amazon.com/IAM/latest/UserGuide/id_credentials_mfa_lost-or-broken.html}},
  note         = {Accessed August 2026; rechecked October 24, 2026},
  year         = {2026}
}

@misc{doj_carter_simswap_2026,
  author       = {{U.S. Department of Justice}},
  title        = {Oregon Man Sentenced to 16 Months in Federal Prison for Abusing His Role at Mobile Phone Store to Give Customers' Info to Criminals},
  howpublished = {U.S. Attorney's Office, Central District of California},
  year         = {2026},
  month        = sep,
  note         = {{September} 8 sentencing report. Accessed October 24, 2026},
  url          = {https://www.justice.gov/usao-cdca/pr/oregon-man-sentenced-16-months-federal-prison-abusing-his-role-mobile-phone-store-give}
}

@article{schneier1999attacktrees,
  author  = {Bruce Schneier},
  title   = {Attack Trees},
  journal = {Dr. Dobb's Journal},
  volume  = {24},
  number  = {12},
  year    = {1999},
}

@inproceedings{buldas2006rational,
  author    = {Ahto Buldas and Peeter Laud and Jaan Priisalu and M{\"a}rt Saarepera and Jan Willemson},
  title     = {Rational Choice of Security Measures via Multi-Parameter Attack Trees},
  booktitle = {Critical Information Infrastructures Security (CRITIS)},
  series    = {Lecture Notes in Computer Science},
  volume    = {4347},
  publisher = {Springer},
  year      = {2006},
  pages     = {235--248}
}

@inproceedings{mauw2005foundations,
  author    = {Sjouke Mauw and Martijn Oostdijk},
  title     = {Foundations of Attack Trees},
  booktitle = {Information Security and Cryptology (ICISC)},
  series    = {Lecture Notes in Computer Science},
  volume    = {3935},
  publisher = {Springer},
  year      = {2005},
  pages     = {186--198}
}

@inproceedings{mirian2019hackforhire,
  author = {Ariana Mirian and Joe DeBlasio and Stefan Savage and Geoffrey M. Voelker and Kurt Thomas},
  title = {Hack for Hire: Exploring the Emerging Market for Account Hijacking},
  booktitle = {The World Wide Web Conference},
  publisher = {ACM},
  address = {New York, NY, USA},
  numpages = {11},
  year = {2019},
  doi = {10.1145/3308558.3313489},
  url = {https://storage.googleapis.com/gweb-research2023-media/pubtools/5019.pdf}
}

@misc{psd2_directive,
  author = {{European Parliament and Council of the European Union}},
  title = {Directive ({EU}) 2015/2366 of 25 {N}ovember 2015 on Payment Services in the Internal Market},
  howpublished = {Official Journal of the European Union, L 337, pp.~35--127},
  year = {2015},
  month = dec,
  note = {Article 97. Accessed November 8, 2026},
  url = {https://eur-lex.europa.eu/eli/dir/2015/2366/oj}
}

@misc{google_2sv_2022,
  author = {Guemmy Kim},
  title = {Making You Safer with {2SV}},
  howpublished = {Google, The Keyword},
  year = {2022},
  month = feb,
  note = {Published February 8, 2022; accessed November 8, 2026},
  url = {https://blog.google/technology/safety-security/reducing-account-hijacking/}
}

@misc{eo14028,
  author = {{The White House}},
  title = {Executive Order 14028: Improving the Nation's Cybersecurity},
  howpublished = {Federal Register, vol.~86, no.~93, pp.~26633--26642},
  year = {2021},
  month = may,
  note = {Signed May 12, 2021; Section 3(d). Accessed November 8, 2026},
  url = {https://www.govinfo.gov/content/pkg/FR-2021-05-17/pdf/2021-10460.pdf}
}

@misc{entra_risk_detections,
  author       = {{Microsoft}},
  title        = {What are risk detections? {Microsoft Entra ID Protection}},
  howpublished = {\url{https://learn.microsoft.com/en-us/entra/id-protection/concept-identity-protection-risks}},
  note         = {Accessed November 2026},
  year         = {2026}
}

@inproceedings{wiefling2019rba,
  author    = {Stephan Wiefling and Luigi {Lo Iacono} and Markus D{\"u}rmuth},
  title     = {Is This Really You? An Empirical Study on Risk-Based Authentication Applied in the Wild},
  booktitle = {ICT Systems Security and Privacy Protection (IFIP SEC)},
  year      = {2019},
  pages     = {134--148},
  doi       = {10.1007/978-3-030-22312-0_10}
}

@inproceedings{wiefling2023complexity,
  author    = {Jan-Phillip Makowski and Daniela P{\"o}hn},
  title     = {Evaluation of Real-World Risk-Based Authentication at Online Services Revisited: Complexity Wins},
  booktitle = {Proceedings of the 18th International Conference on Availability, Reliability and Security (ARES)},
  year      = {2023},
  doi       = {10.1145/3600160.3605024}
}

\appendices
\section{Supporting Security and Complexity Results}
\label{app:supporting_results}

\subsection{Asynchronous Model and Boolean Reduction}
\label{app:async_budget_reduction}

We justify the Boolean representation in Section~\ref{sec:model} using the ideal asynchronous model of Mouallem and Eyal~\cite{mouallem2023asynchronous}.

\paragraph{Participants and credentials}
A \emph{protocol}~$P$ is a state machine communicating with the user~$U$ and attacker~$A$; an \emph{execution} is one run for a single account in a fixed scenario.
Players communicate only with~$P$.
We use the credential set~$C$, scenarios, and availability vectors of Section~\ref{sec:model}.
Credential instances and~$P$'s initial information are the same across scenarios; credentials are the players' only private authentication resources.
A message may carry arbitrary data and a proof of any subset of the sender's available credentials.
Proofs are bound to their sender and execution and remain unforgeable indefinitely, including against guessing and replay.
Players may withhold credentials; verification gives no information about unpresented credentials.

\paragraph{Strategies and execution}
A \emph{strategy}~$S_p$ specifies the actions of player~$p\in\{U,A\}$ from her credentials and interaction history; it may remain silent.
The protocol and strategies may use randomness, represented by a collection~$\omega$ of \emph{random tapes}, one infinite bit sequence for each participant.
Each local step performs finite computation and sends finitely many messages.

A \emph{scheduler}~$\gamma$ assigns the players distinct, fixed \emph{session identifiers}~$0$ and~$1$ and controls local steps and message delivery.
Each player knows her own identifier; messages identify their sender without revealing which player is the user, and these identifiers cannot be forged.
The scheduler does not inspect message contents or private random tapes.
The attacker cannot affect the delivery time of the user's messages.

Let~$\Gamma_{\mathrm{adm}}$ be the \emph{admissible} schedulers: in any nonterminating execution, every participant continues taking local steps and every message is eventually delivered without alteration or duplication.
Delays are unbounded and delivery order is unrestricted.
Thus any finite postponement can be extended to an admissible schedule.
Write~$E(P,\sigma,S_U,S_A,\gamma,\omega)$ for the resulting execution.
The protocol may irrevocably select a player, ending the execution; the user \emph{wins} if~$P$ selects her after finitely many steps.

\begin{definition}[Protocol success]
\label{def:async_protocol_success}
A protocol~$P$ succeeds in~$\sigma$ if
\begin{equation}
\label{eq:async_success_quantifiers}
\begin{split}
&\exists S_U\;\forall S_A\;\forall\gamma\in\Gamma_{\mathrm{adm}}\;\forall\omega:\\
&\qquad U\text{ wins in }E(P,\sigma,S_U,S_A,\gamma,\omega).
\end{split}
\end{equation}
Otherwise,~$P$ \emph{fails} in~$\sigma$.
Strategies use only their respective available credentials.
A witnessing~$S_U$ is a \emph{winning strategy}: it may depend on~$P$ and~$\sigma$, but is chosen before the attacker strategy, scheduler, and tapes.
Termination time may depend on the execution.
\end{definition}

The \emph{success profile} of a protocol or mechanism is its set of successful scenarios, denoted by~$\Pi(\cdot)$.
One \emph{dominates} another if its success profile contains the other's.

Prior work~\cite{mouallem2023asynchronous} shows that every protocol in this ideal model, including interactive and randomized protocols, is dominated by a monotone Boolean mechanism, without assumptions on costs or fault probabilities.
The following proposition is a direct consequence of this result.

\begin{proposition}[Boolean domination in the ideal model]
\label{prop:async_boolean_domination}
For every protocol~$P$ on~$n\ge1$ credentials, there is one non-constant monotone Boolean rule~$M$ such that
\[
\forall\sigma\in\Pi(P),\qquad M(\sigma^U)=1\quad\text{and}\quad M(\sigma^A)=0.
\]
\end{proposition}
Non-constancy follows whenever the protocol succeeds in some scenario; otherwise, any single-credential rule suffices.
%

\paragraph{Boolean implementation and budgets}
Any mechanism~$M$ can be implemented by a protocol that selects the sender of the first valid proof of a set~$S\subseteq C$ with~$M(S)=1$, ignoring all other messages.
Under the execution model above, this protocol succeeds exactly when~$M(\sigma^U)=1$ and~$M(\sigma^A)=0$, and hence has success profile~$\Pi(M)$.

Given an attack cost function, the security level~$t(P)$ of a protocol~$P$ is the minimum cost of a scenario in which~$P$ fails.
By Proposition~\ref{prop:async_boolean_domination}, for any protocol~$P$, there exists a Boolean mechanism that dominates~$P$.
We now compare their security levels.

\begin{claim}[Domination does not lower the security level]
\label{claim:async_security_level}
Let~$P$ be a protocol and~$M$ a mechanism that dominates it.
Then, at every attack cost function, the security level of~$P$ is at most that of~$M$,~${t(P)\le t(M)}$.
\end{claim}
\begin{proof}
Since~$M$ dominates~$P$,~${\Pi(P)\subseteq\Pi(M)}$, so every scenario in which~$M$ fails is one in which~$P$ fails.
Being non-constant,~$M$ rejects some set, and being monotone, it also rejects every subset of that set, including the empty set.
No credential is available to the user in the all-loss scenario, so she cannot authenticate and~$M$ fails there.
Hence the minimum defining~$t(M)$ is taken over a set containing the all-loss scenario, and the minimum defining~$t(P)$ over a superset of it.
Since there are finitely many scenarios, both minima are attained at every attack cost function, and the one over the superset is no larger:
\begin{equation*}
t(P)=\min_{\sigma:\,P\text{ fails in }\sigma}\cost(\sigma)\le\min_{\sigma:\,M\text{ fails in }\sigma}\cost(\sigma)=t(M).\qedhere
\end{equation*}
\end{proof}

The same~$M$ works for every attack cost function and budget~$b\ge0$: if~$P$ succeeds in every scenario of cost at most~$b$, then so does~$M$.
Since we seek optimal mechanisms, it is sufficient to consider only monotone Boolean mechanisms.

%

\subsection{Security Characterization Proofs}
\label{app:security_characterization_proofs}

\begin{restate}{Observation~\ref{thm:secureMechCriteria}}
    \securityCriterionStatement
\end{restate}
\begin{proof}
    By Definition~\ref{def:success},~${M}$ fails in a scenario~${\sigma}$ if and only if the attacker can satisfy the mechanism,~${M(\sigma^A)=1}$, or the user cannot,~${M(\sigma^U)=0}$.

    In the first direction, let~${M}$ be an~${n}$-credential Boolean mechanism, secure against attacks with budget~${b}$.
    Assume for contradiction that at least one of the two conditions does not hold.
    If the first condition does not hold, then there exists a set~${e_i}$ such that~${\wlk(e_i) \leq b}$.
    Since their leak cost is at most~${b}$, the attacker chooses all the credentials in~${e_i}$
    and performs a leak or theft attack on each (choosing the cheaper option); such an attack costs at most~${b}$.
    The attacker can satisfy the mechanism, therefore, the attack defeats~${M}$,
    contradicting the assumption that~${M}$ is secure against attacks with budget~${b}$.

    Otherwise, if the second condition does not hold,
    then there exists a subset of credentials~${H\subseteq C}$ with cost~${\wls(H)\leq b}$,
    where for every set of credentials~${e_j}$ it holds that~${H\cap e_j \neq \emptyset}$.
    The attacker chooses all the credentials from~${H}$ and performs a loss or theft attack on each.
    This is an attack of cost at most~${b}$.
    In this case, the user cannot satisfy the mechanism, therefore, the attack defeats~${M}$.
    This again contradicts the assumption that~${M}$ is secure against attacks with budget~${b}$.
    Overall, we showed that if~${M}$ is secure against attacks with budget~${b}$, then both conditions hold.

    In the second direction, given that the two conditions hold,
    assume for contradiction that the mechanism~${M}$ is not secure against attacks with budget~${b}$.
    Then there exists an attack with budget~${b}$ that defeats~${M}$, i.e., a scenario~${\sigma}$ of cost at most~${b}$ in which~${M}$ fails, and by Definition~\ref{def:success} at least one of the following holds in~${\sigma}$:
    (1) The attacker can satisfy the mechanism,~${M(\sigma^A)=1}$, or
    (2) the user cannot,~${M(\sigma^U)=0}$.

    In case 1, the attacker is able to satisfy the mechanism.
    This means there exists at least one~${e_i}$ such that the attacker has access to all the credentials it contains.
    Every credential in~${e_i}$ was leaked or stolen, at a cost of at least its extended-leak cost~${\wlk(c)=\min(\wleak(c),\wtheft(c))}$, so~${\wlk(e_i)\le\cost(\sigma)\le b}$, contradicting the first condition.
    In case 2, the user cannot satisfy any of the~${e_i}$ terms, so each of these terms contains at least one credential
    that the attacker stole or caused to be lost.
    Let~${H}$ be the set of credentials that the attacker performed a loss or theft attack on in~${\sigma}$.
    Then for every set~${e_j}$ it holds that~${H\cap e_j \neq \emptyset}$.
    Each credential in~${H}$ cost the attacker at least its extended-loss cost~${\wls(c)=\min(\wloss(c),\wtheft(c))}$, so~${\wls(H)\le\cost(\sigma)\le b}$, contradicting the second condition.

    Overall, we showed that both directions hold, and thus the observation holds.
\end{proof}

\begin{restate}{Corollary~\ref{cor:secureMechAttackBudget}}
    \securityLevelStatement
\end{restate}
\begin{proof}
Let~$
q:=\min\big(\leaksec(M),\losssec(M)\big)$.
Let~${e_1,\ldots,e_m}$ be the minimal accepted sets of~${M}$, and fix~${b\ge0}$.
The first condition of Observation~\ref{thm:secureMechCriteria}
holds if and only if every term~$e_i$
has extended-leak cost greater than~$b$.
Since~${\leaksec(M)}$ is the minimum of these term costs (Definition~\ref{def:leak_loss_security}), this is equivalent to~${b<\leaksec(M)}$.

The second condition of Observation~\ref{thm:secureMechCriteria}
holds if and only if every hitting set of~$\{e_1,\ldots,e_m\}$
has extended-loss cost greater than~$b$.
Since~${\losssec(M)}$ is the minimum loss cost of a hitting set (Definition~\ref{def:leak_loss_security}), this is equivalent to~${b<\losssec(M)}$.

By Observation~\ref{thm:secureMechCriteria},~${M}$ is secure against budget~${b}$ if and only if both conditions hold, equivalently if and only if~${b<q}$.
Thus an attack of cost at most~${q}$ defeats~${M}$, while no attack of cost less than~${q}$ does.
The minimum cost of defeating~${M}$ is therefore~${q}$, so~${t(M)=q}$ by Definition~\ref{def:security_level}.
\end{proof}

\subsection{Zero Attack Costs}
\label{app:zero_cost_credentials}
We consider cases where the attack costs may be zero. 
\begin{claim}[Zero attack costs]
\label{claim:zero_cost_credentials}
Let~$C$ be a set of credentials with non-negative extended-leak and extended-loss attack costs.
Let~${D\subseteq C}$ consist of all credentials whose extended loss and leak costs are both positive.
If~${D\neq\emptyset}$, then~${t^*(C)=t^*(D)}$, and any optimal mechanism on~${D}$ is optimal on~${C}$ when it ignores~${C\setminus D}$.
If~${D=\emptyset}$, every mechanism on~${C}$ has security level~${0}$.
\end{claim}
\begin{proof}
We first bound the security of every mechanism on~${C}$, obtaining zero when~${D=\emptyset}$, and then show that an optimal mechanism on nonempty~${D}$ attains the bound by ignoring the other credentials.

Let~${Z:=\{c\in C:\wlk(c)=0\}}$ be the set of all credentials with zero extended-leak costs.
For any~${T\subseteq D}$, let~${S=T\cup Z}$.
Every credential outside~${D\cup Z}$ has zero extended-loss cost, so
\begin{align*}
\wlk(S)&=\wlk(T),\\
\wls(C\setminus S)&=\wls(D\setminus T).
\end{align*}
Any mechanism~${M}$ accepting~${S}$ is defeated by an extended-leak attack on~${S}$; if it rejects~${S}$, an extended-loss attack on~${C\setminus S}$ defeats it.
Hence
\[
\begin{aligned}
t(M)&\le\max\bigl(\wlk(S),\wls(C\setminus S)\bigr)\\
&=\max\bigl(\wlk(T),\wls(D\setminus T)\bigr).
\end{aligned}
\]
If~${D=\emptyset}$, then~${T=\emptyset}$ and~${t(M)=0}$ for every~${M}$.
Otherwise, fix any mechanism~${M}$ on~${C}$.
The bound holds for every~${T\subseteq D}$, so
\[
t(M)\le\min_{T\subseteq D}\max\bigl(\wlk(T),\wls(D\setminus T)\bigr).
\]
Since~${D}$ is nonempty and both extended costs of every credential in~${D}$ are positive, Theorem~\ref{thm:exact_t_star} identifies this minimum as~${t^*(D)}$.
Thus~${t(M)\le t^*(D)}$ for every mechanism~${M}$ on~${C}$; maximizing over these mechanisms gives~${t^*(C)\le t^*(D)}$.

Conversely, extend any optimal mechanism~${N}$ on nonempty~${D}$ to~${C}$ by setting~${M(S)=N(S\cap D)}$.
Every failing scenario on~${C}$ restricts to a failing scenario on~${D}$ with no greater cost, and every failing scenario on~${D}$ extends at the same cost by leaving the other credentials safe.
Thus~${t(M)=t(N)=t^*(D)}$, proving the reverse inequality and the optimality of the extension.
\end{proof}

\subsection{Impossibility at Half the Credentials}
\label{subsec:cap}

If the attacker with budget~${b}$ can afford the extended leak of any~${\lceil n/2\rceil}$ credentials and, alternatively, the extended loss of any such set, no mechanism is secure against attacks with budget~${b}$.
Theorem~\ref{thm:exact_t_star} recovers this bound by splitting the credentials into sets of sizes~${\lceil n/2\rceil}$ and~${\lfloor n/2\rfloor}$.
The exact threshold can be strictly smaller under heterogeneous costs.

\begin{remark}[Intuition: a simple partition breaks security]
    Suppose~${C=C_\loss\cup C_\leak}$, with~${C_\loss \cap C_\leak = \emptyset}$, is a partition satisfying
    \[
        \wlk(C_\leak)\le b,
        \qquad
        \wls(C_\loss)\le b.
    \]
    If~${M(C_\leak)=1}$, the attacker causes the extended leak of~${C_\leak}$ and can authenticate.
    Otherwise, causing the extended loss of~${C_\loss}$ leaves the user with~${C_\leak}$, which~${M}$ rejects.
    Thus one of these two affordable attacks defeats~${M}$.
    The corollary below gives a budget condition ensuring that both alternatives are affordable for any partition into sets of sizes~${\lceil n/2\rceil}$ and~${\lfloor n/2\rfloor}$.
\end{remark}

\begin{corollary}[Half-credential impossibility]
    \label{thm:CAP}
    Let~${M}$ be any mechanism on~${n}$ credentials~${C=\{c_i\}_{i=1}^n}$, and write
    \begin{align*}
        \lk &:= \max_{S\subseteq C,\ |S|=\lceil n/2\rceil} \wlk(S),\\
        \ls &:= \max_{S\subseteq C,\ |S|=\lceil n/2\rceil} \wls(S)
    \end{align*}
    for the respective costs of leaking and causing the loss of the most expensive~${\lceil n/2\rceil}$ credentials (equivalently, the sums of the~${\lceil n/2\rceil}$ largest~${\wlk}$- and~${\wls}$-costs).
    If the attacker's budget~${b}$ is at least~${\max(\lk, \ls)}$,
    then there exists a subset~${P\subseteq C}$ with~${|P|\le\lceil n/2\rceil}$ such that at least one of the following holds:
    \begin{enumerate}
        \item the attacker can afford the extended leak of~${P}$, producing a scenario~${\sigma}$ with~${M(\sigma^A)=1}$ in which she can authenticate, or
        \item the attacker can afford the extended loss of~${P}$, producing a scenario~${\sigma}$ with~${M(\sigma^U)=0}$ in which the user is locked out.
        \end{enumerate}
\end{corollary}
\begin{proof}
We repeat the two cases in the proof of Theorem~\ref{thm:exact_t_star}, on whether~${M}$ accepts a subset achieving the minimum in Equation~\ref{eq:t_star_definition}, with that subset replaced by a set of~${\lceil n/2\rceil}$ credentials.
Let~${M}$ be any mechanism and~${b\ge\max(\lk,\ls)}$.
Choose~${S\subseteq C}$ with~${|S|=\lceil n/2\rceil}$.
Then~${\wlk(S)\le\lk\le b}$, since~${\lk}$ is the maximum extended-leak cost over sets of that size.
Also~${\wls(C\setminus S)\le\ls\le b}$, since the complement contains at most~${\lceil n/2\rceil}$ credentials and costs are nonnegative.

If~${M(S)=1}$, take~${P=S}$ and perform a leak or theft attack on each credential in~${P}$, choosing the cheaper option and leaving all other credentials safe.
The total cost is~${\wlk(P)\le b}$, and the attacker's availability vector is~${\sigma^A=\mathbf{1}_S}$, so~${M(\sigma^A)=M(S)=1}$.
If~${M(S)=0}$, take~${P=C\setminus S}$ and perform a loss or theft attack on each credential in~${P}$, choosing the cheaper option and leaving all other credentials safe.
The total cost is~${\wls(P)\le b}$, and the user's availability vector is~${\sigma^U=\mathbf{1}_S}$, so~${M(\sigma^U)=M(S)=0}$.
In either case, the attack affects only~${P}$ and~${|P|\le\lceil n/2\rceil}$, proving the claim.
\end{proof}

The same split in Theorem~\ref{thm:exact_t_star} gives~${t^*(C)\le\max(\lk,\ls)}$.

\subsection{Attack-Cost Evaluation is NP-hard}
\label{subsec:attack_np_hard}

We first show that, given a mechanism by its DNF terms and per-credential loss costs, deciding whether the attacker has a loss attack within a given budget is NP-complete.
We then extend this hardness from loss-security to the total security level~${t(M)}$ by choosing leak costs that make loss the cheaper failure mode.

\begin{definition}[{Attack-Exists}]
Given a mechanism~${M}$ as an explicit list of DNF terms~${e_1,\dots,e_m\subseteq C}$ over a credential set~${C}$, extended-loss costs~${\wls: C \to \mathbb{Q}_{>0}}$, and a budget~${b\in\mathbb{Q}_{\ge0}}$, decide whether there exists a loss attack of cost at most~${b}$ that blocks the user, i.e., whether there exists a set~${H\subseteq C}$ with~${\wls(H)\le b}$ that hits every term (i.e.,~${H\cap e_i \neq \emptyset}$ for all~${i\in[m]}$).
\end{definition}

\begin{theorem}
\label{thm:np_hard_attack}
{Attack-Exists} is NP-complete.
\end{theorem}
\begin{proof}
\textbf{Membership in NP.} 
A witness is the set~${H}$, encoded by~${n}$ membership bits. 
Summing its costs and comparing the result with~${b}$ takes polynomial time in the input bit length, as does checking~${H\cap e_i\neq\emptyset}$ against every term. 
Thus verification is polynomial in the full input length.

\textbf{NP-hardness.} 
We reduce from the NP-complete problem {Weighted Set Cover}~\cite{karp1972reducibility,garey_johnson}: given a universe~${U=\{u_1,\dots,u_m\}}$, sets~${S_1,\dots,S_r\subseteq U}$ with~${\bigcup_j S_j = U}$, positive integer weights~${c(S_j)}$, and a nonnegative integer target~${K}$, decide whether some sub-collection covering~${U}$ has total weight at most~${K}$.

Given such an instance, construct credentials~${C=\{c_1,\dots,c_r\}}$, one per set, with extended-loss cost~${\wls(c_j) := c(S_j)}$. 
For each element~${u_i\in U}$, define the DNF term as
\[
e_i := \{\, c_j \in C : u_i \in S_j \,\}, \qquad i=1,\dots,m.
\]
Those terms are nonempty since~${\bigcup_j S_j = U}$. 
Let the budget be~${b:=K}$.
This construction takes time polynomial in the size of the Set Cover instance.

By construction,~${H\subseteq C}$ hits every term~${e_i}$ if and only if, for every element~${u_i}$, some~${c_j\in H}$ has~${u_i\in S_j}$.
Equivalently,~$H$ hits every term if and only if~${\{S_j : c_j \in H\}}$ covers~${U}$. 
Moreover~${\wls(H) = \sum_{c_j\in H} c(S_j)}$ is exactly the weight of that cover. 
Therefore, there exists~${H}$ with~${\wls(H)\le K}$ hitting every~${e_i}$ if and only if the Set Cover instance has a cover of weight at most~${K}$:
a loss attack of cost at most~${b}$ exists in the constructed instance if and only if the original Set Cover instance has a cover of weight at most~${K}$.
\end{proof}

\begin{corollary}
\label{cor:np_hard_eval}
Computing the exact loss-security level for a general mechanism given by its DNF terms is NP-hard.
\end{corollary}
\begin{proof}
Consider an instance of {Attack-Exists}, consisting of a mechanism~${M}$ given by its DNF terms, extended-loss costs~${\wls}$, and a budget~${b\in\mathbb{Q}_{\ge0}}$.
Compute~${\losssec(M)}$ for this mechanism and these costs, and answer yes if and only if~${\losssec(M)\le b}$.
This is correct because a loss attack of cost at most~${b}$ exists exactly when the minimum cost of a set hitting every term is at most~${b}$.
Since the comparison takes polynomial time, a polynomial-time algorithm for computing~${\losssec(M)}$ would decide {Attack-Exists} in polynomial time. The latter is NP-complete by Theorem~\ref{thm:np_hard_attack}, so computing the exact loss-security level is NP-hard.
\end{proof}

\begin{corollary}[Hardness of evaluating a DNF mechanism]
\label{cor:dnf_security_np_hard}
Given a mechanism~${M}$ as an explicit list of DNF terms and positive integer extended-loss and extended-leak costs, computing its security level~${t(M)}$ is NP-hard.
\end{corollary}
\begin{proof}
Consider the loss-security of a mechanism whose extended-loss costs are positive integers and whose DNF terms are nonempty.
Let~${B:=\wls(C)}$, and assign every credential extended-leak cost~${\wlk(c):=B+1}$.
Every term costs at least~${B+1}$ to leak, whereas losing all credentials costs~${B}$ and hits every term.
Thus~${\leaksec(M)\ge B+1>B\ge\losssec(M)}$, and by Corollary~\ref{cor:secureMechAttackBudget}, we get
\[
t(M)=\min\bigl(\leaksec(M),\losssec(M)\bigr)=\losssec(M).
\]
The sum~${B}$ and all added costs have polynomial encoding length, so the construction takes polynomial time.
Let~${\wloss(c)=\wls(c)}$ and~${\wleak(c)=\wtheft(c)=B+1}$ for every credential.
Assume, for contradiction, that there exists a polynomial-time algorithm for computing~${t(M)}$.
Given an instance of {Attack-Exists} with attack budget~${b}$, apply the construction above and run this algorithm.
Since the mechanism and its extended-loss costs are unchanged, the returned value~${t(M)=\losssec(M)}$ is exactly the minimum loss-attack cost in the original instance.
Answering yes if and only if this value is at most~${b}$ therefore decides the original {Attack-Exists} instance.
Both the construction and the comparison take polynomial time. 
Combined with Theorem~\ref{thm:np_hard_attack}, this would give a polynomial-time algorithm for {Weighted Set Cover}.
This reduction establishes NP-hardness.
\end{proof}

\end{document}